\documentclass[twocolumn]{aastex63}

\usepackage{graphicx}
\usepackage[T1]{fontenc}
\usepackage{aecompl}
\usepackage[]{amsmath}

\usepackage{color}
\usepackage{float}
\usepackage{natbib}
\usepackage[normalem]{ulem}

\usepackage{longtable}
\usepackage{booktabs}
\usepackage{makecell}
\usepackage{array}
\newcolumntype{M}[1]{>{\centering\arraybackslash}m{#1}}

\usepackage{xspace}
\usepackage{soul}
\usepackage{placeins}
\usepackage{atbegshi}
\newcommand{\handlethispage}{}
\newcommand{\discardpagesfromhere}{\let\handlethispage\AtBeginShipoutDiscard}
\newcommand{\keeppagesfromhere}{\let\handlethispage\relax}

\graphicspath{{figures/}}

\newcommand{\uat}[2]{#1}
\makeatletter
\def\@submitted{Accepted for publication in ApJ}
\makeatother

\shorttitle{GC study based on ACS images}
\shortauthors{Zhang et al.}
\graphicspath{{./}{figures/}}

\begin{document}

\title{A census of globular clusters in nearby early-type galaxies based on Hubble ACS/WFC observations}



\author{Qimin Zhang}
\affiliation{Department of Astronomy, School of Physics and Astronomy, and Key Laboratory for Particle Astrophysics and Cosmology (MOE)/Shanghai Key Laboratory for Particle Physics and Cosmology, Shanghai Jiao Tong University, Shanghai 200240, People's Republic of China}
\affiliation{State Key Laboratory of Dark Matter Physics, School of Physics and Astronomy, Shanghai Jiao Tong University, Shanghai 200240, China}
\author[0000-0002-4718-3428]{Chengze Liu}
\thanks{czliu@sjtu.edu.cn}
\affiliation{Department of Astronomy, School of Physics and Astronomy, and Key Laboratory for Particle Astrophysics and Cosmology (MOE)/Shanghai Key Laboratory for Particle Physics and Cosmology, Shanghai Jiao Tong University, Shanghai 200240, People's Republic of China}
\affiliation{State Key Laboratory of Dark Matter Physics, School of Physics and Astronomy, Shanghai Jiao Tong University, Shanghai 200240, China}
\author[0000-0002-5762-7571]{Wenting Wang}
\thanks{wenting.wang@sjtu.edu.cn}
\affiliation{Department of Astronomy, School of Physics and Astronomy, and Key Laboratory for Particle Astrophysics and Cosmology (MOE)/Shanghai Key Laboratory for Particle Physics and Cosmology, Shanghai Jiao Tong University, Shanghai 200240, People's Republic of China}
\affiliation{State Key Laboratory of Dark Matter Physics, School of Physics and Astronomy, Shanghai Jiao Tong University, Shanghai 200240, China}
\author[0000-0003-4672-8497]{Kaixiang Wang}
\affiliation{Department of Astronomy, Peking University, Beijing, China Kavli Institute for Astronomy and Astrophysics, Peking University, Beijing, China}
\author[0000-0001-9852-9954]{Oleg~Y.~Gnedin}
\affiliation{Department of Astronomy and Astrophysics, University of Michigan, Ann Arbor, MI, USA}
\author{Hao Tian}
\affiliation{National Astronomical Observatories, Chinese Academy of Sciences, 20A Datun Road, Beijing 100101, China}
\author[0000-0002-2073-2781]{Eric W. Peng}
\affiliation{NSF's NOIRLab, 950 N. Cherry Avenue, Tucson, AZ 85719, USA}
\author[0000-0003-1184-8114]{Patrick C\^ot\'e}
\affiliation{National Research Council of Canada, Herzberg Astronomy \& Astrophysics Research Centre, Victoria, BC, V9E 2E7, Canada}
\author[0000-0002-8224-1128]{Laura Ferrarese}
\affiliation{National Research Council of Canada, Herzberg Astronomy \& Astrophysics Research Centre, Victoria, BC, V9E 2E7, Canada}
\author[0000-0002-5049-4390]{Sungsoon Lim}
\affiliation{Division of Science Education, Kangwon National University, Chuncheon 24341, Republic of Korea}
\affiliation{Kangwon National University Research Institute for Mathematical Sciences, Chuncheon 24341, Republic of Korea}




\begin{abstract}

We present a homogeneous analysis of globular cluster (GC) systems in 45 nearby early-type galaxies observed with HST ACS/WFC, supplemented by reference galaxy samples from the ACS Virgo and Fornax Cluster Surveys. A multi-parameter selection pipeline, incorporating magnitude, ellipticity, color, concentration index, and half-light radius measurements from \textsc{ishape}, yields a clean and internally consistent GC sample. Composite color distributions reveal clear bimodality in luminous galaxies, while fainter systems show weaker bimodality or nearly unimodal distributions. The $(g-z)$ color of the red GC subpopulation strongly correlates with host galaxy luminosity, whereas the blue subpopulation exhibits a weaker dependence. Shell galaxies display systematically lower red GC fractions and less pronounced color bimodality than galaxies of comparable luminosity. After correcting for distance-dependent resolution effects, we confirm a global correlation between GC size and host galaxy luminosity. By fitting S\'ersic models to projected GC number-density profiles, we find that GC system effective radii scale approximately with those of their host galaxies, with a median ratio of $R_{\mathrm{e,GC}} \sim 2.9\,R_{\mathrm{e,*}}$. The relation between GC number and halo mass is broadly consistent with previous studies, while the relation between GC system size and halo mass is generally consistent with predictions from cosmological simulations. These results provide a robust framework for future wide-field space-based surveys.

\end{abstract}



\section{Introduction}
\label{sec:intro}

Globular clusters (GCs) are dense, gravitationally bound stellar systems that usually formed in the early universe and typically host predominantly old ($\gtrsim10$~Gyr) stellar populations. In contrast to young star clusters, GCs trace the early stages of galaxy assembly and star formation and therefore provide key fossil records of galaxy formation and evolution \citep[e.g.,][]{1991ARA&A..29..543H,2006ARA&A..44..193B,2018RSPSA.47470616F}. This connection has motivated extensive observational efforts to identify and characterize GC populations in diverse galactic environments.

Deep, multi-band photometric surveys have mapped extragalactic GC systems over a wide range of host galaxy masses and environments. Detailed investigations have been carried out for individual galaxies \citep[e.g.,][]{2006MNRAS.366.1230F,2009ApJ...703..939H,2009ApJ...705..237M,2012AA...543A.131R}, as well as for statistically significant galaxy samples, most notably the ACS Virgo Cluster Survey
\citep[][ACSVCS]{2004ApJS..153..223C,2006ApJ...639...95P,2007ApJS..171..101J} and the ACS Fornax Cluster Survey
\citep[][ACSFCS]{2007ApJS..169..213J,2010ApJ...710.1672M,2010ApJ...717..603V}. These studies span nearby systems such as M31 \citep{2014MNRAS.442.2165H}, galaxies at distances of several Mpc \citep{2006AJ....132.2333S}, and more distant cluster environments \citep[e.g., Abell 2744 at $z = 0.308$,][]{2023MNRAS.526.2696H}. Although luminous early-type galaxies have often been emphasized, GC populations in dwarf galaxies \citep{2007ApJ...670.1074M} and late-type galaxies \citep{2024AJ....167...95F} have also been investigated in detail.

In parallel, investigations of extragalactic GCs have revealed several of their physical properties. The GC luminosity function is well described by a Gaussian function with a nearly universal turnover magnitude at $M_V \simeq -7.4$ \citep[e.g.,][]{2007ApJS..171..101J}. In massive galaxies, the GC color distributions frequently exhibit bimodality, commonly interpreted as the presence of metal-poor and metal-rich subpopulations \citep{2006ApJ...639...95P}. Structural analyses further indicate that GCs have a relatively narrow distribution of half-light radii, with typical sizes of $r_{\mathrm{h}}\sim2$--3~pc \citep{2005ApJ...634.1002J}. On global scales, both the total number of GCs and the spatial extent of GC systems correlate with host galaxy luminosity and size, highlighting the close connection between GC systems and their host galaxies \citep[e.g.,][]{2025ApJS..276...34L,2025ApJ...978...33L}.

The \textit{Hubble Space Telescope} (HST) has played a pivotal role in pushing GC research beyond the Local Group. Imaging with WFPC2, ACS, and WFC3 has enabled the detection and characterization of marginally resolved GCs in galaxies up to tens of Mpc \citep[e.g.,][]{2001AJ....121.2974L,2004ApJ...611..220C,2021MNRAS.503.2406A}. In particular, ACS/WFC stands out due to its combination of high spatial resolution, stable point-spread function, and well-calibrated photometric performance, making it well suited for GC detection and structural measurements despite its relatively limited field of view.

However, apart from the landmark ACSVCS and ACSFCS projects, no comprehensive GC investigation has systematically and homogeneously explored the large archival volume of ACS/WFC imaging accumulated over the past two decades, spanning multiple galaxy surveys and observing programs. In this study, we seek to address this gap by combining suitable ACS/WFC observations from the HST archive, processing them with the latest official HST pipeline, and using a self-consistent procedure for data reduction and GC selection. Our objectives are to validate the GC selection methodology, explore correlations between global GC system properties and host galaxy properties, revisit and test established consensus results, and provide GC candidate catalogs for as many galaxies as possible within the ACS/WFC footprint.

This paper is organized as follows. Section~\ref{sec:data} describes the galaxy sample, the associated imaging data, and the data reduction procedures. Section~\ref{sec:gc_selection} presents our GC candidate selection methodology and its validation using ACSVCS galaxies. Section~\ref{sec:results} presents the main results, including the color distributions and radial color gradients of the GC systems, the dependence of GC sizes on host galaxy properties, and the scaling relations between the global properties of GC systems and those of their host galaxies and dark matter halos. Finally, we summarize the findings and discuss their implications in Section~\ref{sec:concl}.

\section{Data}
\label{sec:data}

\subsection{Galaxy sample}
\label{subsec:galaxy_sample}

For the construction of our galaxy sample, we use the 50~Mpc Galaxy Catalog \citep[50MGC;][]{2024AJ....167...31O} as the parent catalog. It contains 15,424 nearby galaxies within a distance of 50~Mpc. We apply the following selection criteria:
\begin{enumerate}
\item We require distances $D<40$~Mpc.
\item We require stellar masses $M_\star>10^9~M_\odot$.
\item We classify a galaxy as early-type if it has \texttt{best\_type = early} in the 50MGC or belongs to the ATLAS$^{3D}$ early-type sample \citep{2011MNRAS.413..813C}. ATLAS$^{3D}$ provides independent visual classifications of 260 elliptical and lenticular galaxies, allowing us to retain morphologically identified early types when the catalog classifications differ.
\end{enumerate}
These criteria yield a parent sample of 999 galaxies. The distance limit is adopted to enable robust measurements of GC half-light radii with HST/ACS imaging, while the stellar-mass cut removes very low-mass systems for which GC populations are generally sparse and difficult to characterize statistically.

Some relatively massive and more distant galaxies in our sample overlap with the bright early-type galaxies studied by \citet{2023ApJS..265....9H}, which include a number of brightest cluster galaxies. Their published GC candidate catalogs provide useful reference samples for characterizing the distribution of genuine GCs and background contaminants at larger distances, and are therefore used in our Gaussian mixture model analysis described in Section~\ref{subsubsec:gmm_fitting}.

For the primary analysis sample, we exclude galaxies from the ACSVCS and ACSFCS surveys because they have already been investigated in detail. \footnote{NGC~1316 and NGC~1344 are also included in the ACSFCS survey. We retain these two shell galaxies in our primary sample because shell galaxies are relatively rare, and the filter combinations used here differ from that adopted by the ACSFCS (F475W--F850LP). For both galaxies, the exposure in the bluer filter used here is longer than the ACSFCS F475W exposure. In analyses that combine galaxies from ACSFCS with our sample, we consistently adopt the measurements derived from the filter combinations used in this work for these two systems.} Nevertheless, we process the full set of 100 ACSVCS galaxies and 43 ACSFCS galaxies using the method presented in this study, and employ them as a reference sample to optimize our GC selection criteria and subsequent analysis: (1) to benchmark and validate GC selection; (2) to extend the analyses to include more lower-luminosity galaxies; (3) to improve statistical robustness by increasing the sample size; and (4) to enable comparisons between different samples, since the ACSVCS and ACSFCS galaxies trace more coherent cluster environments than our heterogeneous sample. When ACSVCS or ACSFCS galaxies are included in the analysis, we explicitly state this in the figure captions and text.

Spiral galaxies are not included in this study because the structure and star forming regions along spiral arms substantially increase contamination and complicate the identification of GC candidates. We will extend our analysis to late-type galaxies in a future study.

\subsection{Imaging data}

This study is based on imaging data obtained with the Wide Field Channel (WFC) of the Advanced Camera for Surveys \citep[ACS;][]{1998SPIE.3356..234F} on board the \textit{Hubble Space Telescope} (HST). ACS/WFC provides substantially improved sensitivity and a larger field of view than earlier instruments, enabling efficient optical and near-infrared observations of nearby galaxies.

ACS/WFC has a $202\arcsec \times 202\arcsec$ field of view and a $4096\times4096$ pixel CCD detector, corresponding to a plate scale of $\sim0.05\arcsec$ per pixel, and covers an effective wavelength range of approximately $350$ to $1050$ nm. At distances comparable to the Virgo cluster, these characteristics provide sufficient angular resolution to resolve compact sources such as GCs, while minimizing crowding effects in dense regions. The combination of high throughput, stable image quality, and relatively large sky coverage makes ACS/WFC well suited for studies of extragalactic GCs. Nevertheless, ACS/WFC mainly covers the inner regions of many nearby GC systems. Outer-halo GCs can differ in size and properties, as observed in the Milky Way (MW) and M31 \citep{2004MNRAS.354..713V,2014MNRAS.442.2165H}. Limited coverage may affect the measured GC properties and involve significant extrapolation to the inferred global GC-system sizes and numbers. We will therefore be careful when discussion relevant conclusions that may be affected by this. 

We query the Mikulski Archive for Space Telescopes (MAST)\footnote{\url{https://mast.stsci.edu/portal/Mashup/Clients/Mast/Portal.html}}
for ACS/WFC observations within a radius of $0.01^\circ$ of each galaxy in our sample. We restrict the dataset to galaxies with multiple exposures in at least two broad-band ACS/WFC filters that are sufficiently separated in wavelength to provide a meaningful color index. We mainly consider the following five filters: F435W (Johnson $B$), F475W (SDSS $g$), F606W (broad $V$), F814W (broad $I$), and F850LP (SDSS $z$). Throughout this paper, ACS/WFC filters F475W and F850LP are referred to interchangeably as $g$ and $z$, respectively. When observations are obtained in other filter combinations, the photometry is transformed to the common F475W--F850LP ($g-z$) system as described in Section~\ref{subsubsec:aperture_ext_corr}. Combinations of filters that are too close in wavelength, such as F435W$-$F475W or F814W$-$F850LP, are excluded because they do not provide meaningful color indices.

The resulting primary dataset comprises 45 galaxies selected from the 50MGC. The basic galaxy properties, including coordinates and distances, are adopted from 50MGC for both our primary sample and the ACSVCS/ACSFCS galaxies used as reference and supplementary samples, although the latter are not explicitly listed in Table~\ref{tbl:sample_galaxies}.

In addition to these basic properties, Table~\ref{tbl:sample_galaxies} also lists the extinction-corrected apparent $g$-band magnitude, $m_{\mathrm{g,0}}$, the stellar mass, $M_\star$, and the effective radius, $R_{\mathrm{e}}$, used in this work. The subscript ``0'' in Table~\ref{tbl:sample_galaxies} explicitly denotes extinction-corrected quantities. For simplicity, we omit this subscript in the following text, figures, and equations; unless otherwise stated, all magnitudes and colors used in this work are extinction-corrected.

For galaxies covered by the DESI Legacy Imaging Surveys, we adopt the $g$- and $z$-band photometry from the DR9 or DR10 catalogs after cross-matching with our sample \citep{2019AJ....157..168D}. Although stellar masses are available in 50MGC, we recompute $M_\star$ for all galaxies to ensure consistency with the photometry adopted in this work. For galaxies with DESI measurements, $M_\star$ is estimated from the $g$- and $z$-band luminosities using the color-dependent mass-to-light relations of \citet{2003ApJS..149..289B}, which assume a diet-Salpeter initial mass function:
\begin{align}
\log_{10}(M_\star/L_g) &= -0.367 + 0.698\,(g-z), \\
\log_{10}(M_\star/L_z) &= -0.171 + 0.322\,(g-z).
\end{align}
We adopt the $g$-band estimate as the nominal stellar mass and use the difference between the $g$- and $z$-band estimates as the stellar-mass uncertainty.

For galaxies not covered by the DESI Legacy Imaging Surveys, we estimate both the $g$-band magnitude and the stellar mass from the available Johnson $B$- and $V$-band photometry. The $g$-band magnitude is transformed from $B$ and $V$ using the relation from \citet{2005AJ....130..873J},
\begin{equation}
g = V + 0.60(B-V) - 0.12 .
\end{equation}
The stellar mass is then estimated using the $B$- and $V$-band mass-to-light relations of \citet{2003ApJS..149..289B},
\begin{align}
\log_{10}(M_\star/L_B) &= -0.942 + 1.737\,(B-V), \\
\log_{10}(M_\star/L_V) &= -0.628 + 1.305\,(B-V).
\end{align}
We adopt the $B$-band estimate as the nominal stellar mass and use the difference between the $B$- and $V$-band estimates as the stellar-mass uncertainty.

For the effective radius, we primarily adopt the DESI Legacy Surveys \texttt{shape\_r} measurement. For galaxies without reliable DESI coverage or measurements, we derive $R_{\mathrm{e}}$ from the bluer-band HST image used in our analysis via two-dimensional surface-brightness fitting with a S\'ersic model implemented in \textsc{galfit} \citep{2010AJ....139.2097P}. Luminous early-type galaxies, especially those with $M_{\mathrm{B}} < -20.5$, often exhibit partially depleted cores, and their surface-brightness profiles are more accurately described by a core-S\'ersic model than by a standard S\'ersic profile \citep{2003AJ....125.2951G, 2004AJ....127.1917T}. For such galaxies, we perform fits using the core-S\'ersic model available in \textsc{imfit} \citep{2015ApJ...799..226E}, and adopt the resulting effective radius as the final $R_{\mathrm{e}}$ value used in our analysis; for several core-S\'ersic ACSVCS galaxies, we instead use the published effective radii from \citet{2006ApJS..164..334F, 2026arXiv260718414F}.

For each observation, we download the calibrated \texttt{flc} products\footnote{\texttt{flc} is the official file suffix for calibrated, flat-fielded, and charge transfer efficiency (CTE)-corrected individual exposure images.} produced by the \textsc{Calacs} pipeline \citep{2020ASPC..527..647D}. These single-exposure images are used as the starting point to enable position-dependent point spread function (PSF) measurements. We then produce stacked images with \textsc{AstroDrizzle} \citep{2012drzp.book.....G}, construct position-dependent PSF models, detect sources with \textsc{SExtractor} \citep{1996A&AS..117..393B}, and measure GC structural parameters by fitting PSF-convolved King models with \textsc{ishape} \citep{1999A&AS..139..393L}. A detailed description of the reduction is provided in Section~\ref{subsec:pipeline}.

{\centering
\startlongtable
\begin{deluxetable*}{clrrrrrrclrlr}
 \tablewidth{0pt}
 \tabletypesize{\scriptsize}
 \tablecaption{The galaxy sample. This table is available in machine-readable format.
 \label{tab_gal_sample}}
 \tablehead{
  \colhead{ID} &
  \colhead{Name} &
  \colhead{$\alpha_{\mathrm{J2000}}$} &
  \colhead{$\delta_{\mathrm{J2000}}$} &
  \colhead{$m_{\mathrm{g,0}}$} &
  \colhead{$\log(M_\star/M_\odot)$} &
  \colhead{$R_{e}$} &
  \colhead{$D$} &
  \colhead{Obs ID} &
  \colhead{Filter1} &
  \colhead{$T_{\mathrm{exp}}$} &
  \colhead{Filter2} &
  \colhead{$T_{\mathrm{exp}}$} \\  \vspace{-0.6cm}\\
  \colhead{ } &
  \colhead{ } &
  \colhead{(deg)} &
  \colhead{(deg)} &
  \colhead{(mag)} &
  \colhead{ } &
  \colhead{(arcsec)} &
  \colhead{(Mpc)} &
  \colhead{ } &
  \colhead{ } &
  \colhead{(s)} &
  \colhead{ } &
  \colhead{(s)} \\ \vspace{-0.6cm}\\
  \colhead{(1)} &
  \colhead{(2)} &
  \colhead{(3)} &
  \colhead{(4)} &
  \colhead{(5)} &
  \colhead{(6)} &
  \colhead{(7)} &
  \colhead{(8)} &
  \colhead{(9)} &
  \colhead{(10)} &
  \colhead{(11)} &
  \colhead{(12)} &
  \colhead{(13)} }
 \startdata
    \vspace{-0.35cm}  \\              
     1 & VCC 634    & 185.833441 & 15.820418  & 13.74        & 9.38         & 23.06        & 16.50    & jdxr27   & F606W   & 3558  & F814W   & 3217  \\
     2 & NGC 474    & 20.027786  & 3.415338   & 11.85        & 10.82        & 55.68$^{c}$  & 30.48    & j8fk05   & F606W   & 1140  & F814W   & 960   \\
     3 & NGC 1023   & 40.099939  & 39.063253  & 9.39$^{a}$   & 10.81$^{a}$  & 51.00$^{b}$  & 9.70     & jbhc07   & F475W   & 776   & F850LP  & 1316  \\
       &            &            &            &              &              &              &          & jbhc01   & F475W   & 768   & F850LP  & 1308  \\
       &            &            &            &              &              &              &          & jbhc06   & F475W   & 768   & F850LP  & 1308  \\
       &            &            &            &              &              &              &          & jbhc04   & F475W   & 768   & F850LP  & 1308  \\
       &            &            &            &              &              &              &          & jbhc58   & F475W   & 768   & F850LP  & 1308  \\
       &            &            &            &              &              &              &          & jbhc05   & F475W   & 768   & F850LP  & 1308  \\
       &            &            &            &              &              &              &          & jbhc03   & F475W   & 768   & F850LP  & 1308  \\
       &            &            &            &              &              &              &          & jbhc02   & F475W   & 776   & F850LP  & 1316  \\
     4 & NGC 1172   & 45.400125  & -14.836611 & 11.97        & 10.42        & 47.89        & 21.20    & j9cz03   & F475W   & 1380  & F850LP  & 3005  \\
     5 & NGC 1316   & 50.674956  & -37.208308 & 8.90         & 11.63        & 53.31$^{c}$  & 19.85    & j6n201   & F435W   & 1860  & F814W   & 4860  \\
     6 & NGC 1344   & 52.081809  & -31.068161 & 10.69        & 10.93        & 36.82        & 21.00    & j8fk03   & F606W   & 1062  & F814W   & 960   \\
     7 & NGC 1407   & 55.049650  & -18.580457 & 10.12        & 11.45        & 55.46        & 25.10    & j6m602   & F435W   & 1500  & F814W   & 680   \\
     8 & NGC 1426   & 55.704639  & -22.108392 & 11.79        & 10.59        & 27.92        & 22.40    & j9cz09   & F475W   & 1375  & F850LP  & 3023  \\
     9 & NGC 1439   & 56.208309  & -21.920721 & 11.69        & 10.74        & 37.32        & 26.70    & j9cz06   & F475W   & 1375  & F850LP  & 3023  \\
    10 & NGC 1527   & 62.100541  & -47.897028 & 11.10        & 10.72        & 35.88        & 18.17    & jc2l01   & F435W   & 1168  & F814W   & 1244  \\
    11 & NGC 1533   & 62.466074  & -56.118457 & 11.00        & 10.84        & 46.77        & 19.41    & j96l02   & F606W   & 2288  & F814W   & 4950  \\
       &            &            &            &              &              &              &          & j96l01   & F606W   & 2288  & F814W   & 4950  \\
    12 & NGC 2350   & 108.300785 & 12.266092  & 11.80$^{a}$  & 10.46$^{a}$  & 14.81$^{b}$  & 25.25    & jdba1z   & F606W   & 696   &         &       \\
       &            &            &            &              &              &              &          & jdkg1z   &         &       & F814W   & 674   \\
    13 & NGC 2768   & 137.906052 & 60.037323  & 10.53        & 11.05        & 73.39$^{c}$  & 22.20    & j8dt02   & F435W   & 680   & F814W   & 700   \\
    14 & NGC 2865   & 140.875759 & -23.161576 & 11.46$^{a}$  & 10.96$^{a}$  & 92.81$^{c}$  & 37.83    & j8fk02   & F606W   & 1020  & F814W   & 960   \\
    15 & NGC 2904   & 142.570814 & -30.385004 & 11.90$^{a}$  & 10.42$^{a}$  & 16.63$^{b}$   & 23.90    & jdba4b   & F606W   & 696   &         &       \\
       &            &            &            &              &              &              &          & jdkg4b   &         &       & F814W   & 674   \\
    16 & NGC 3073   & 150.216959 & 55.618880  & 13.46        & 9.93         & 16.03        & 34.00    & j9cz05   & F475W   & 1428  & F850LP  & 3490  \\
    17 & NGC 3115   & 151.308132 & -7.718498  & 9.25         & 10.93        & 75.46        & 9.68     & jbvb04   & F475W   & 824   & F850LP  & 1170  \\
       &            &            &            &              &              &              &          & jbvb06   & F475W   & 824   & F850LP  & 1170  \\
       &            &            &            &              &              &              &          & jbvb01   & F475W   & 824   & F850LP  & 1170  \\
       &            &            &            &              &              &              &          & jbvb02   & F475W   & 824   & F850LP  & 1170  \\
       &            &            &            &              &              &              &          & jbvb03   & F475W   & 722   & F850LP  & 1137  \\
       &            &            &            &              &              &              &          & jbvb05   & F475W   & 824   & F850LP  & 1170  \\
    18 & NGC 3156   & 153.171894 & 3.129342   & 12.56        & 10.09        & 20.60        & 22.30    & j9cz02   & F475W   & 1380  & F850LP  & 2972  \\
    19 & NGC 3258   & 157.223302 & -35.605386 & 11.47$^{a}$  & 10.98$^{a}$  & 13.93$^{b}$  & 32.50    & j6m603   & F435W   & 5360  & F814W   & 2280  \\
    20 & NGC 3268   & 157.502886 & -35.325532 & 11.42$^{a}$  & 11.11$^{a}$  & 18.45$^{b}$  & 35.30    & j6m604   & F435W   & 5360  & F814W   & 2280  \\
    21 & NGC 3377   & 161.926566 & 13.985641  & 10.65        & 10.31        & 43.70        & 10.42    & j9cz08   & F475W   & 1380  & F850LP  & 3005  \\
    22 & NGC 3379   & 161.956653 & 12.581638  & 9.80         & 10.83        & 40.00        & 11.32    & jb1l03   & F475W   & 754   & F850LP  & 1275  \\
       &            &            &            &              &              &              &          & jb1l06   & F475W   & 754   & F850LP  & 1275  \\
       &            &            &            &              &              &              &          & jb1l04   & F475W   & 754   & F850LP  & 1275  \\
       &            &            &            &              &              &              &          & jb1l05   & F475W   & 754   & F850LP  & 1275  \\
       &            &            &            &              &              &              &          & jb1l02   & F475W   & 760   & F850LP  & 1285  \\
    23 & NGC 3384   & 162.070416 & 12.629338  & 10.18        & 10.48        & 50.02        & 9.42     & jbvu05   & F475W   & 800   & F850LP  & 1290  \\
       &            &            &            &              &              &              &          & jbvu06   & F475W   & 780   & F850LP  & 1305  \\
       &            &            &            &              &              &              &          & jbvu04   & F475W   & 780   & F850LP  & 1305  \\
    24 & NGC 3585   & 168.321242 & -26.754877 & 9.93         & 11.28        & 62.78$^{c}$  & 20.40    & jdch03   & F475W   & 806   & F850LP  & 1185  \\
       &            &            &            &              &              &              &          & jdch04   & F475W   & 806   & F850LP  & 1185  \\
    25 & NGC 3610   & 169.605291 & 58.786236  & 11.35        & 11.06        & 9.98$^{c}$   & 34.80    & j6n203   & F435W   & 1080  & F814W   & 6060  \\
    26 & NGC 3818   & 175.489008 & -6.155603  & 12.10        & 10.88        & 26.04        & 36.50    & j9cz04   & F475W   & 1380  & F850LP  & 2987  \\
    27 & NGC 3923   & 177.757326 & -28.805953 & 9.88         & 11.36        & 67.52        & 21.30    & j8fk01   & F606W   & 1140  & F814W   & 978   \\
    28 & NGC 3957   & 178.506435 & -19.568753 & 12.40        & 10.32        & 30.57        & 20.32    & j8o301   & F435W   & 3720  & F814W   & 940   \\
       &            &            &            &              &              &              &          & j8o302   & F435W   & 3720  & F814W   & 940   \\
    29 & NGC 4033   & 180.144750 & -17.842611 & 12.15        & 10.38        & 20.27        & 21.50    & j9cz07   & F475W   & 1380  & F850LP  & 3017  \\
    30 & NGC 4278   & 185.028264 & 29.280640  & 10.64        & 10.80        & 24.63        & 16.07    & j9nm07   & F475W   & 702   & F850LP  & 1200  \\
       &            &            &            &              &              &              &          & jb1l01   & F475W   & 758   & F850LP  & 1287  \\
       &            &            &            &              &              &              &          & j9nm08   & F475W   & 702   & F850LP  & 1200  \\
       &            &            &            &              &              &              &          & j9nm10   & F475W   & 702   & F850LP  & 1200  \\
       &            &            &            &              &              &              &          & j9nm06   & F475W   & 676   & F850LP  & 1240  \\
    31 & NGC 4589   & 189.354291 & 74.191861  & 11.27        & 10.74        & 26.34        & 22.40    & j9ar03   & F435W   & 1500  & F814W   & 1600  \\
    32 & NGC 4600   & 190.095729 & 3.117716   & 12.92        & 9.30         & 19.04        & 9.29     & jbz213   & F606W   & 820   & F814W   & 1038  \\
    33 & NGC 4696   & 192.205320 & -41.311071 & 10.67        & 11.67        & 47.29$^{c}$  & 39.80    & j6m606   & F435W   & 5440  & F814W   & 2320  \\
    34 & NGC 4697   & 192.149694 & -5.800771  & 9.67         & 10.92        & 64.22        & 12.40    & j8vg01   & F475W   & 750   & F850LP  & 1210  \\
    35 & NGC 4710   & 192.411541 & 15.164971  & 11.35        & 10.57        & 51.48        & 16.50    & j9ew02   & F475W   & 1164  & F814W   & 1000  \\
    36 & NGC 4866   & 194.862711 & 14.170995  & 11.59        & 11.06        & 47.06        & 31.75    & j9ew05   & F475W   & 2694  & F814W   & 1640  \\
    37 & NGC 5308   & 206.751702 & 60.973064  & 12.17        & 10.64        & 26.03        & 26.20    & j9ew04   & F475W   & 2270  & F814W   & 1210  \\
    38 & NGC 5322   & 207.313452 & 60.190476  & 10.72        & 11.23        & 56.77$^{c}$  & 31.90    & j6m609   & F435W   & 3390  & F814W   & 820   \\
    39 & NGC 5353   & 208.361394 & 40.283144  & 11.51        & 11.18        & 24.61$^{c}$  & 35.65    & je7w51   & F475W   & 1064  & F814W   & 1064  \\
    40 & NGC 5475   & 211.301673 & 55.741853  & 12.97        & 10.22        & 20.16        & 26.08    & j9ew03   & F475W   & 3820  & F814W   & 2320  \\
    41 & NGC 6684   & 282.241167 & -65.173444 & 11.06        & 9.93         & 25.82        & 8.70     & je0y04   & F606W   & 760   & F814W   & 760   \\
    42 & NGC 7049   & 319.750866 & -48.560810 & 10.89        & 11.33        & 47.67$^{c}$  & 29.90    & j6m612   & F435W   & 3480  & F814W   & 1200  \\
    43 & NGC 7173   & 330.513915 & -31.973746 & 12.54        & 10.58        & 13.78        & 31.30    & j9cz10   & F475W   & 1375  & F850LP  & 3075  \\
    44 & NGC 7457   & 345.249708 & 30.144889  & 11.34        & 10.17        & 47.09        & 12.10    & jcpy02   & F475W   & 1102  & F850LP  & 1050  \\
       &            &            &            &              &              &              &          & jcpy01   & F475W   & 1102  & F850LP  & 1050  \\
    45 & PGC 28923  & 150.043203 & 2.155949   & 14.31        & 9.70         & 5.92         & 27.79    & j8pu4a   & F475W   & 2028  &         &       \\
       &            &            &            &              &              &              &          & j8pu49   &         &       & F814W   & 2028  \\
\enddata
\tablenotetext{}{
NOTE--
(1) ID;
(2) galaxy name;
(3)--(4) right ascension and declination in degrees (J2000);
(5) extinction-corrected apparent magnitude in the $g$ band;
(6) logarithm of the stellar mass in solar units;
(7) effective radius;
(8) galaxy distance;
(9) HST observation ID;
(10)--(13) filter names and corresponding exposure times.
Columns (2)--(4) and (8) are adopted from the 50~Mpc Galaxy Catalog \citep[50MGC;][]{2024AJ....167...31O}.
For galaxies covered by the DESI Legacy Imaging Surveys, column (5) is computed from the DESI $g$-band photometry, column (6) is recomputed from the DESI $g$- and $z$-band photometry using the mass-to-light relations of \citet{2003ApJS..149..289B}, and column (7) is adopted from the DESI Legacy Surveys \texttt{shape\_r} measurement \citep{2019AJ....157..168D}.
Values marked with $^{a}$ in columns (5) and (6) are instead derived from Johnson $B$- and $V$-band photometry: $m_{\mathrm{g,0}}$ is estimated using the transformation of \citet{2005AJ....130..873J}, and $M_\star$ is computed using the $B$- and $V$-band mass-to-light relations of \citet{2003ApJS..149..289B}.
Values marked with $^{b}$ and $^{c}$ in column (7) have effective radii derived from S\'ersic fits using \textsc{galfit} and core-S\'ersic fits using \textsc{imfit}, respectively; see text for details.
Columns (9)--(13) give the HST/ACS observations used in this work.
}
\label{tbl:sample_galaxies}
\end{deluxetable*}
}

\subsection{Data reduction}
\label{subsec:pipeline}
\vspace{2em}
\subsubsection{Image and PSF drizzling}

As a first step, we use \textsc{AstroDrizzle} to combine the individual \texttt{flc} images into stacked \texttt{drc} images \footnote{\texttt{drc} is the official file suffix for calibrated, geometrically-corrected, dither-combined, and CTE-corrected images produced by \textsc{AstroDrizzle}}. \textsc{AstroDrizzle} aligns and combines multiple dithered exposures, corrects for geometric distortion, and removes cosmic rays and bad pixels. The resulting images have improved image quality and sampling, as well as higher signal-to-noise ratio, facilitating subsequent photometric and structural measurements.  Although standard \texttt{drc} images can be retrieved directly from the MAST archive, we generate the drizzle images ourselves to ensure full consistency with the PSF modeling described below. 

Accurate characterization of the PSF is critical for robust measurements of GC sizes. The ACS/WFC PSF varies across the detector and evolves with time, and many of our images contain too few suitable stars to support an empirical, image-by-image PSF determination. We therefore adopt the focus-diverse, spatially variable empirical ACS/WFC PSF library of \citet{2018acs..rept....8B}, which provides a local PSF model at arbitrary positions within a given \texttt{flc} exposure. 

Because these PSF models are defined for individual \texttt{flc} exposures rather than for the combined, drizzled \texttt{drc} images used for our analysis, we generate the PSF models for \texttt{drc} images in the following way. For each \texttt{flc} exposure contributing to a given \texttt{drc} image, we populate a blank frame with the focus- and spatially-variable ACS/WFC PSF models evaluated on a regular grid with a spacing of 60 pixels. These synthetic PSF \texttt{flc} images are then processed through the same drizzling pipeline and with the same parameters used for the science \texttt{flc} images. This procedure yields a corresponding drizzled \texttt{drc} PSF map. For each detected source in the \texttt{drc} image, we adopt the spatially nearest PSF in this map as its PSF model.

\subsubsection{Source detection}

For each drizzled image, we detect sources and measure aperture magnitudes with \textsc{SExtractor} on the AB magnitude system. The key \textsc{SExtractor} parameters adopted in this work are summarized in Table~\ref{tbl:Sextractor_parameter}.

\begin{table}
\centering
\begin{tabular*}{\columnwidth}{@{\extracolsep{\fill}}l c}
\hline\hline
Parameter              & Adopted Value \\
\hline
DETECT\_MINAREA        & 5 \\
THRESH\_TYPE           & RELATIVE \\
DETECT\_THRESH         & 2 \\
DEBLEND\_NTHRESH       & 32 \\
DEBLEND\_MINCONT       & 0.00001 \\
FILTER\_NAME           & \texttt{default.conv} \\
\hline
\end{tabular*}
\caption{Adopted \textsc{SExtractor} parameter settings. For more distant galaxies ($D > 20$~Mpc), we use \texttt{DETECT\_MINAREA}$=4$ and \texttt{DETECT\_THRESH}$=1.5$ in order to compensate for the relatively lower signal-to-noise ratio and the degraded image quality.}
\label{tbl:Sextractor_parameter}
\end{table}

Source detection is performed independently in the two available bands (blue and red). We retain only objects detected in both bands at consistent positions and reject single-band detections. This cross-band requirement suppresses spurious detections caused by noise fluctuations or residual cosmic rays, which are unlikely to appear coherently in both images.

To enhance the detectability of faint, marginally resolved sources, we adopt the default \textsc{SExtractor} convolution filter (a $3\times3$ Gaussian-like kernel with an effective full width at half maximum of $\sim2$ pixels). Because filtering can occasionally cause isolated hot pixels or other artifacts to be false detections, we additionally repeat the detection without filtering and discard sources that are not recovered in the unfiltered run.

For the final source list, we use \textsc{SWarp} \citep{2010ascl.soft10068B} to generate $240\times240$ pixel cutouts centered on each object, without resampling, for the subsequent two-dimensional light profile fitting with \textsc{ishape}.

\subsubsection{Light profile fitting}
\label{subsubsec:ishape_params}

\textsc{ishape} \citep{1999A&AS..139..393L} is a widely used code for fitting two-dimensional analytic surface brightness models to marginally resolved sources and to derive their structural parameters. For each detected source, we fit a PSF convolved King profile plus a constant local background.

Following the requirements of \textsc{ishape}, the fitting is performed with PSF sampled on a grid with a pixel scale $10\times$ finer than that of the science image (hereafter the $10\times$-subsampled PSF). We therefore interpolate our native image scale PSF by a factor of 10. We have verified that this interpolation yields results consistent with the PSF subsampling procedure recommended in the \textsc{ishape} documentation via the IRAF/\texttt{seepsf} task.

We adopt the King model \citep{1962AJ.....67..471K}, which provides a good description of GC light profiles with a dense core and a truncated outer envelope. The functional form implemented in \textsc{ishape} is:
\begin{equation}
\begin{split}
f(z) = 
\begin{cases} 
\left( \frac{1}{\sqrt{1 + z^2}} - \frac{1}{\sqrt{1 + c^2}} \right)^2 & \text{for } z < c, \\ 
0 & \text{for } z \geq c,
\end{cases}\\
z = z(x, y, \alpha, w_x, w_y), \quad c = r_{\mathrm{t}} / r_{\mathrm{c}},
\end{split}
\end{equation}
where $z$ is dimensionless elliptical radius, defined by the pixel coordinates $(x, y)$ relative to the source center, the position angle $\alpha$ (measured counterclockwise from the image $x$-axis), and FWHM along the major and minor axes, $w_x$ and $w_y$, respectively (the \textsc{ishape} manual for details).

The King model includes a concentration parameter, $c$, defined as the ratio of the tidal radius $r_{\mathrm{t}}$ to the core radius $r_{\mathrm{c}}$, $c \equiv r_{\mathrm{t}} / r_{\mathrm{c}}$. Although $c$ can be treated as a free parameter, \citet{2009ApJ...699..254H} showed that, for marginally resolved sources, the derived half-light radius $r_{\mathrm{h}}$ depends only weakly on the assumed concentration. We adopt the KING30 model in \textsc{ishape}, which represents a King profile with the concentration fixed at $c=30$ \citep{1996AJ....112.1487H,1999A&AS..139..393L,2001AJ....121.2974L}. Although this fixed concentration may be less appropriate for the better-resolved GCs in our nearest galaxies, refitting the GC candidates in the five nearest galaxies with the concentration as a free parameter (KINGn model) gives very similar $r_{\mathrm{h}}$ measurements. Given this agreement, we retain the KING30 model for all galaxies to ensure a uniform analysis.

Because most GCs have low ellipticities, we fit spherical models (\texttt{ELLIPTICAL=NO}), which reduces the number of free parameters and improves the stability of the fits. In this configuration, only FWHM is a free model parameter, which can be converted to $r_{\mathrm{h}}$ by an empirical factor depending on the concentration: $r_{\mathrm{h}} = 1.48 \times \mathrm{FWHM}$ when $c=30$. Other important \textsc{ishape} parameters we used are listed in Table~\ref{tbl:Ishape_parameter}.

\begin{table}
\centering
\begin{tabular*}{\columnwidth}{@{\extracolsep{\fill}}l c}
\hline\hline
Parameter        & Adopted Value \\
\hline
FITRAD           & 20 \\
SHAPE            & KING30 \\
FWHMMAX          & 1 \\
FWHMTOL          & 0.0001 \\
EPADU            & 1 \\
RON              & 5 \\
ELLIPTICAL       & NO \\
\hline
\end{tabular*}
\caption{Adopted \textsc{ishape} parameter settings. The values of \texttt{FITRAD} and \texttt{FWHMMAX} are allowed to vary to optimize the fits (see the text), and keep all other parameters fixed.}
\label{tbl:Ishape_parameter}
\end{table}

To ensure robust measurements across the range of intrinsic source sizes (from typical GCs to extended GCs or contaminants), we run \textsc{ishape} in three stages with progressively larger upper bounds on the FWHM (\texttt{FWHMMAX}). The first run uses a relatively small \texttt{FWHMMAX}, optimized for the typical GCs ($r_{\mathrm{h}} = 6~\mathrm{pc}$). We then repeat the fit with (\texttt{FWHMMAX}) increased by factors of 2 and 5 to accommodate intrinsically extended clusters and to characterize background galaxies, which is important for the subsequent Gaussian mixture model (GMM) separation of GCs and contaminants (Section~\ref{subsubsec:gmm_fitting}).

The fitting radius (\texttt{FITRAD}) is adjusted with distance based on the tests. We adopt \texttt{FITRAD}$=20$ pixels for galaxies with $D \le 30~\mathrm{Mpc}$ and \texttt{FITRAD}$=10$ pixels for more distant galaxies with $D > 30~\mathrm{Mpc}$. This choice ensures that the fitting region adequately covers the GC profile while minimizing the inclusion of unnecessary background noise. 

Given that GCs are often marginally resolved, size measurement can fail in one of two bands for very compact, low signal to noise ratio (S/N) sources. We adopt the fit result in the bluer band as the default $r_{\mathrm{h}}$ measurement. The diffraction-limited PSF in shorter wavelength is typically narrower, providing higher spatial resolution and more robust size measurements for marginally resolved sources. This $r_{\mathrm{h}}$ value is used in the subsequent analysis.

\subsubsection{Aperture magnitude correction}
\label{subsubsec:aperture_ext_corr}

Aperture magnitudes are obtained from \textsc{SExtractor}. We adopt the 8-pixel diameter aperture magnitude and correct it to ``infinity'' aperture using the tabulated ACS/WFC encircled-energy corrections of \citet{2016AJ....152...60B}. As a consistency check, we also derive the empirical 8-pixel to infinity corrections from unsaturated stars in each image and find them to agree with the tabulated values within the measurement uncertainties.

Galactic extinction is calculated using the SFD dust map and the F99 reddening law \citep{1998ApJ...500..525S,1999PASP..111...63F}, adopting ACS/WFC filter specific extinction coefficients from \citet{2011ApJ...737..103S}.

The aperture and extinction corrected magnitudes are adopted as our final GC photometry. When a uniform magnitude or color is required across heterogeneous filter combinations, we convert the corrected photometry to a common reference system (F475W or F475W$-$F850LP) using empirical relations derived from GC candidates in two well-studied galaxies with multi-band HST images (Appendix~\ref{app:mag_conversion}). Unless otherwise specified, all subsequent analyses are based on these converted magnitudes.

\section{Sample selection}
\label{sec:gc_selection}
\subsection{GC candidate selection}

The initial source catalogs include contamination from fake detections (e.g., detector artifacts and residual image defects), as well as foreground stars and background galaxies. In this subsection, we describe the criteria used to identify and remove these contaminants and to define the final GC candidate sample.

\subsubsection{Removal of star contamination}
\label{subsubsec:star_removal}

As an initial step, we identify and remove foreground stars by cross-matching our source catalogs with {\it Gaia} and Pan-STARRS1, when the corresponding external catalogs are available. Since both catalogs may include compact stellar systems, we apply additional criteria to the matched sources. For {\it Gaia}, we require $(F_{\mathrm{BP}}+F_{\mathrm{RP}})/F_{\mathrm{G}}<1.7$, which efficiently excludes extended sources exhibiting excess flux in the BP and RP bands \citep{2020ApJS..250...17L}. For Pan-STARRS1, we adopt $M_{\mathrm{g,PSF}}-M_{\mathrm{g,Kron}}<0.05$. Point sources are generally well described by PSF magnitudes, whereas extended sources typically have brighter Kron magnitudes, with the Kron magnitude estimating the total flux within an adaptive aperture scaled to the source light profile \citep{2014MNRAS.437..748F}. For galaxies covered by both external catalogs, we classify an object as a foreground star only when it satisfies the selection criteria in both {\it Gaia} and Pan-STARRS1. When only one catalog is available, the classification is based solely on that catalog. For galaxies without coverage from either catalog, no source is removed at this stage based on external star catalogs.

We note that the limiting magnitudes of {\it Gaia} and Pan-STARRS1 are shallower than those reached by the ACS/WFC imaging. Consequently, a fraction of faint foreground stars may remain unmatched and therefore cannot be completely removed at this stage. However, as discussed subsequently in Sections~\ref{subsubsec:rh_criteria}, additional morphological selection criteria based on structural parameters provide further rejection of possible star contaminants.

\subsubsection{Concentration criteria}
\label{subsubsec:ci_criteria}

The concentration index (CI) is a simple, empirical measure of source compactness by comparing fluxes measured in small and large apertures. Since most extragalactic GCs are only marginally resolved in ACS/WFC images, they are expected to exhibit lower CI values than extended background galaxies, and we therefore use CI as an initial morphological criterion. \footnote{We do not adopt the \textsc{SExtractor} parameter {\tt CLASS\_STAR} based on its star-galaxy separation as a primary morphological criterion because it depends sensitively on signal-to-noise ratio and image quality, and is not directly calibrated for distinguishing marginally resolved GCs from compact background galaxies in our data. We instead use the empirically calibrated CI criteria, together with structural parameters from \textsc{ishape}, for source classification.}

\begin{figure}
\centering
\includegraphics[width=1\linewidth]{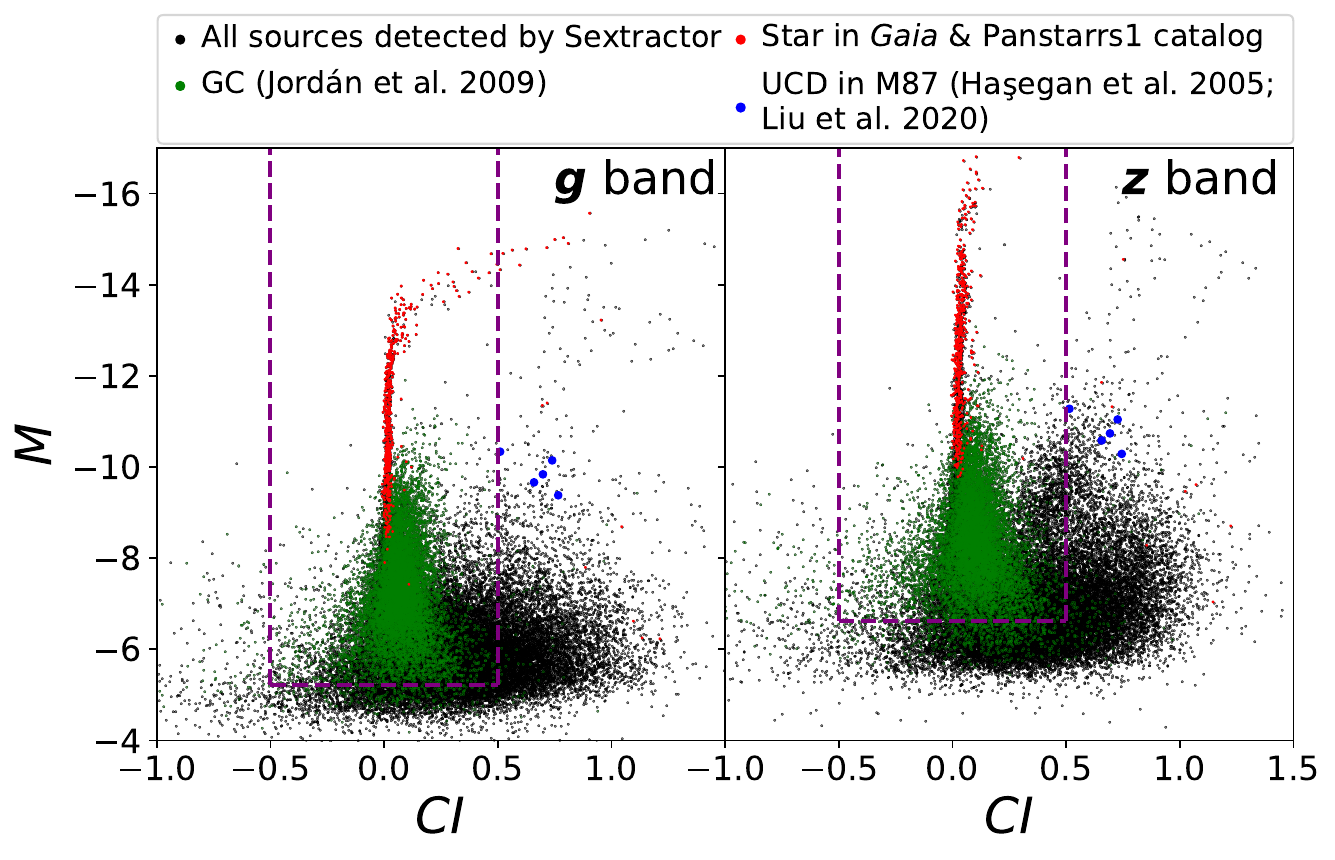}
\caption{Absolute magnitude versus concentration index (CI) for sources  detected in 100 ACSVCS galaxy images (black points). The left and right panels show the $g$ and $z$ wavebands, respectively. Green points denote sources matched to the published ACSVCS GC catalog, and red points near CI$\approx 0$ indicate foreground stars identified in Section~\ref{subsubsec:star_removal}. Blue points mark five ultra-compact dwarfs (UCDs) in the M87 field \citep{2005ApJ...627..203H,2020ApJS..250...17L}, illustrating the CI separation between GCs and UCDs. Dashed lines indicate the adopted CI--magnitude selection region, open at the bright end. Absolute magnitudes for foreground stars and background galaxies (sources with large CI) are computed assuming the distance of the corresponding galaxy and therefore do not reflect their intrinsic luminosities.}
\label{fig:ci_selection}
\end{figure}

In this study, the concentration index (CI) is defined as the difference between aperture-corrected magnitudes measured within circular apertures of diameter 8 and 16 pixels ($CI_{8-16}$). Because aperture corrections are applied to both apertures, unresolved point sources have $CI_{8-16}$ values close to zero, as shown in Figure~\ref{fig:ci_selection} (the red dots).

To determine CI criteria for GC selection, we measure $CI_{8-16}$ for all \textsc{Sextractor} sources in the 100 ACSVCS galaxies and cross-match to the published ACSVCS GC catalog \citep[the green dots in Figure~\ref{fig:ci_selection},][]{2009ApJS..180...54J} and UCD catalog \citep[the blue dots in Figure~\ref{fig:ci_selection},][]{2005ApJ...627..203H, 2020ApJS..250...17L} as an empirical reference. Based on the distribution shown in Figure~\ref{fig:ci_selection}, we adopt relatively conservative CI criteria as:
\begin{equation}
\begin{aligned}
-0.5 &< CI_{8-16} < 0.5
\end{aligned}
\end{equation}
We only retain objects that satisfy the CI criteria in both bands, which eliminates most of the extended background galaxies.

\subsubsection{Magnitude and color criteria}
\label{subsubsec:mag_color_selection}
As a further selection, we consider the ranges of absolute magnitude and color in which GCs are most likely to be found. We use the GC sample of M87 from the ACSVCS catalog as a reference for our selection criteria, after cross-matching the catalog GC candidates with sources detected in our own imaging data.

Quantitative selection criteria are derived from the empirical distributions of $M_{\mathrm{F475W}}$, $M_{\mathrm{F850LP}}$, and ${\mathrm{F475W-F850LP}}$ by fitting the magnitude distributions with a skewed Gaussian model and the color distribution with a two-component Gaussian mixture model. The adopted limits are then defined by the outer $3\sigma$ boundaries of the best-fit models. For the magnitude distributions, we apply only the faint-end ($+3\sigma$) limits in practice, in order to exclude very faint contaminants and noise-dominated detections while avoiding any bright-end cut that may remove intrinsically luminous GC candidates. For the color distribution, the full interval enclosed by the outermost $3\sigma$ boundaries of the two Gaussian components is adopted.

The resulting selection criteria are:
\begin{equation}
\begin{aligned}
& M_{\mathrm{F475W}} < -5.23, \\
& M_{\mathrm{F850LP}} < -6.63, \\
0.58 < &\mathrm{F475W} - \mathrm{F850LP} < 1.86.
\end{aligned}
\label{eq:gc_selection_criteria}
\end{equation}

As described in Section~\ref{subsubsec:aperture_ext_corr}, when photometry is originally obtained in other filter combinations, the corrected magnitudes and colors are first transformed into the common reference system of F475W and F850LP using the empirical relations derived in Appendix~\ref{app:mag_conversion}. The converted values are then subject to the same selection criteria defined above.

\subsubsection{Structural parameter criteria}
\label{subsubsec:rh_criteria}

In addition to the selection based on the expected intrinsic physical properties of GCs (such as magnitude and color), several further criteria are applied. As a first step, sources that could not be successfully fit by \textsc{ishape} are excluded. Furthermore, since most GCs are expected to exhibit nearly spherical morphologies, sources with excessively large ellipticities, based on isophotal measurements from \textsc{SExtractor} and considering the average value from images of two bands, are removed. These steps naturally eliminate image artifacts and very low S/N sources. 

Moreover, imposing a lower limit on the best-fit half-light radius also helps to suppress contamination from foreground stars. As stars can be regarded as nearly perfect point sources, they are either not successfully fit by \textsc{ishape} or yield best-fit sizes that are extremely close to zero. Therefore, this criterion provides an effective way to further exclude unresolved stellar sources.

The exact criteria adopted in this stage of the selection are as follows:
\begin{equation}
\begin{aligned}
&r_{\mathrm{h}} > 1.0\,\mathrm{pc},\\
&e < 0.4.
\end{aligned}
\end{equation}

The lower limit in size may exclude a small fraction of genuine compact GCs. We have checked that for our MW, there are only 5 GCs out of 152 (3.3\%) having $r_{\mathrm{h}}<1$~pc \citep{2010arXiv1012.3224H}, so the fraction is low taking our MW as an example. Moreover, Such small radii are difficult to measure reliably at the distances of our sample, and we therefore retain the 1~pc lower limit.

\begin{figure*}
    \centering
    \includegraphics[width=0.9\textwidth]{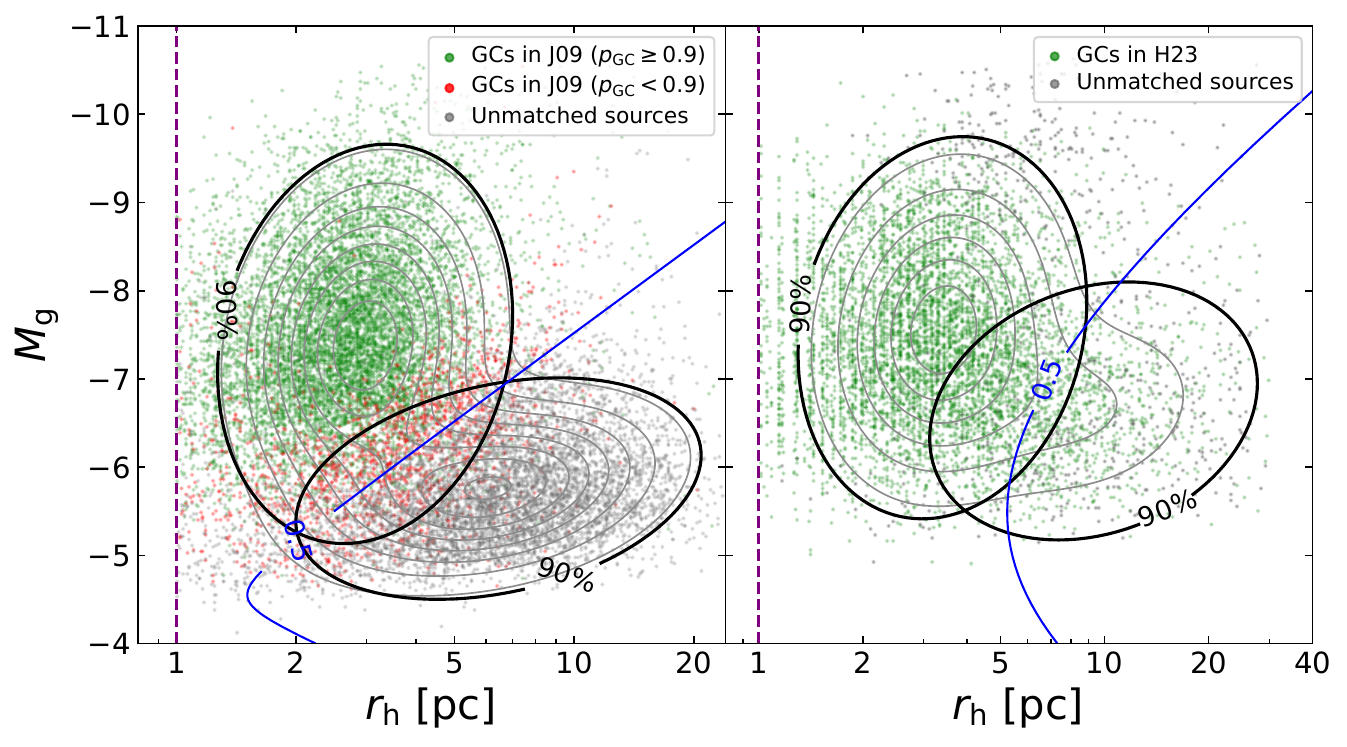}
    \caption{GMM separation of GC candidates and background contaminants in the $M_{\mathrm{g}}$--$r_{\mathrm{h}}$ plane. {\bf Left:} Nearby-galaxy model constructed from sources in ACSVCS images after applying the CI and color selections. Sources cross-matched with the J09 ACSVCS GC catalog are shown as external references: green points denote high-confidence GCs ($p_{\mathrm{GC}}\geq0.9$), red points denote lower-confidence matches ($p_{\mathrm{GC}}<0.9$), and gray points are unmatched sources. {\bf Right:} Distant-galaxy model constructed from sources in relatively distant galaxies in our sample that overlap with the H23 BCG catalog; matched H23 GC sources are overplotted only for visual inspection. In both panels, black contours show the 90\% envelopes of the two Gaussian components, the blue contour marks the 50\% posterior probability boundary of the GC-dominated component, and the purple dashed line indicates the adopted lower reliable size limit of $r_{\mathrm{h}}=1$~pc. The nearby model is applied to galaxies with $D\leq24$~Mpc, while the distant-galaxy model is applied to galaxies with $D>24$~Mpc.}
    \label{fig:gmm_fitting}
\end{figure*}

\subsubsection{Gaussian mixture model to remove background contamination}
\label{subsubsec:gmm_fitting}

We separate GC candidates from background contaminants using a method similar to that described in Section~2 of \citet{2009ApJS..180...54J} (hereafter J09), which also presents GC candidate catalogs for 100 ACSVCS galaxies. We first apply all selection criteria described above (except the magnitude cut) to sources extracted from the images of these 100 ACSVCS galaxies, which have a mean distance of 17.0~Mpc. The resulting distribution in the $M_{\mathrm{g}}$--$r_{\mathrm{h}}$ plane (left panel of Figure~\ref{fig:gmm_fitting}, where $M_{\mathrm{g}}$ is calculated assuming the host-galaxy distance) shows two dominant components corresponding to genuine GCs and background contaminants. We therefore fit a two-component Gaussian mixture model (GMM) to this distribution and calculate, for each object, the posterior probability of membership in each component. The GC catalogs of J09 are used as an external reference for cross-matching and visual inspection, helping to identify the GC-dominated component and to check the reliability of the resulting GMM separation.

For an observable vector $\mathbf{x} = (\log r_{\mathrm{h}}, M_{\mathrm{g}})$, the posterior probability of belonging to the $k$-th component is given by
\begin{equation}
p(k \mid \mathbf{x}) =
\frac{\pi_k \, \mathcal{N}(\mathbf{x}\mid \boldsymbol{\mu}_k,\boldsymbol{\Sigma}_k)}
{\sum_{j=1}^{2} \pi_j \, \mathcal{N}(\mathbf{x}\mid \boldsymbol{\mu}_j,\boldsymbol{\Sigma}_j)},
\end{equation}
where $\pi_k$ is the mixture weight of the $k$-th component, and $\mathcal{N}(\mathbf{x}\mid \boldsymbol{\mu}_k,\boldsymbol{\Sigma}_k)$ is the probability density of a two-dimensional Gaussian distribution with mean $\boldsymbol{\mu}_k$ and covariance $\boldsymbol{\Sigma}_k$. We identify the GC component as the one with systematically smaller $r_{\mathrm{h}}$ than the background component.

We retain only sources with a posterior probability $p(\mathrm{GC}\mid \mathbf{x})>0.5$. The matched ACSVCS sources with low probability ($p_\mathrm{GC} < 0.9$) are shown for comparison in the left panel of Figure~\ref{fig:gmm_fitting}, illustrating that the GMM recovers the majority of high-confidence ACSVCS GCs while rejecting most contaminants and low-confidence candidates.

At larger distances, the two components overlap more strongly in $M_{\mathrm{g}}$ because background sources appear brighter when their absolute magnitudes are calculated using the larger distance modulus of the corresponding galaxies. We therefore construct a second GMM model for relatively distant galaxies using sources from several galaxies in our own sample. These galaxies are selected because they overlap with the BCG sample of \citet{2023ApJS..265....9H} (hereafter H23), are located at relatively large distances, and contain rich GC systems suitable for defining the source distribution. This subset comprises NGC~3258, NGC~3268, NGC~7049, NGC~1407, NGC~4696, and NGC~5322, with a mean distance of $\sim 32.4$~Mpc. As with the J09 catalogs for the nearby model, the H23 GC catalogs are used only as an external cross-matched reference to visually check the resulting GMM separation in the right panel of Figure~\ref{fig:gmm_fitting}.

Since our galaxy sample spans a wide distance range and many individual galaxies contain too few sources for a stable galaxy-by-galaxy GMM fit, we adopt two distance-dependent GMM models for GC selection as shown in Figure~\ref{fig:gmm_fitting}: the nearby model for galaxies with $D \leq 24$~Mpc (left panel), checked against the J09 ACSVCS catalogs, and the distant-galaxy model for galaxies with $D > 24$~Mpc (right panel), checked against the H23 catalogs. In total, within our main sample, the nearby model is applied to 26 galaxies, while the distant-galaxy model is applied to 19 galaxies.

We note that sources with relatively large $r_{\mathrm{h}}$ and bright magnitudes may also satisfy the GMM selection criteria, but are likely to be ultra-compact dwarfs (UCDs). To minimize such contamination, we apply an empirical upper limit of $r_{\mathrm{h}} < 10$~pc, as UCDs typically exhibit significantly larger sizes than normal GCs. Our adopted upper size limit of 10~pc may exclude some genuine extended GCs. In the Milky Way, for example, 12 of 152 GCs with available size measurements (7.9\%) have $r_{\mathrm{h}}>10$~pc, all at Galactocentric radii $\geq15$~kpc \citep{2010arXiv1012.3224H}. Extended GCs are also found in the outer halo of M31 \citep{2014MNRAS.442.2165H}. Since our ACS/WFC images mainly sample the inner regions of GC systems, the impact of this cut may be modest, but the resulting incompleteness cannot be reliably quantified with the present data because extended GCs cannot always be distinguished from UCDs or background galaxies. 

\subsubsection{Magnitude limit}
\label{subsubsec:mag_comple_cut}

To homogenize completeness across images with different exposure times, we determine a limiting magnitude using the ACS Exposure Time Calculator (ETC)\footnote{\url{https://etc.stsci.edu/etc/input/acs/imaging/}}. For each filter, we set the goal as detecting a point source with a signal-to-noise ratio of $\mathrm{S/N}=10$, adopting the KII3 template from the Bruzual Synthetic Stellar Spectra as a representative GC spectral energy distribution. The ETC provides the exposure time required to reach the desired S/N for a sequence of assumed magnitudes. The resulting exposure time--magnitude relation is then used to determine the depth of each image.

For images observed in F435W, F475W, or F606W, we convert the ETC-based limiting magnitude to the F475W band using empirical relations calibrated from GC candidates in M87 and NGC~1316 (similar to Appendix~\ref{app:mag_conversion}). We then convert the apparent limiting magnitudes to absolute magnitudes using the distances of the host galaxies.

Four galaxies (NGC~2768, NGC3610, NGC~3818, and NGC~5353) are excluded because their relatively shallow imaging depth. We then adopt the shallowest limiting magnitude among the remaining 41 galaxies as our global completeness threshold, $M_{\mathrm{g}} \simeq -6.2$. This limit is $\sim 1$~mag fainter than the turnover of $g$-band GC luminosity function ($M_{\mathrm{g}} \simeq -7.2$, \citealt{2007ApJS..171..101J})

A similar analysis is performed for the redder-band images (F814W and F850LP, corresponding approximately to the $z$ band). The limiting magnitudes in the $z$ band are uniformly fainter than $M_z \simeq -7.2$ in all fields. Given that the peak of the GC luminosity function in the $z$ band is $M_z \simeq -8.2$ \citep{2007ApJS..171..101J}, the $z$-band data thus reach a depth approximately one magnitude deeper than the turnover. Consequently, the imaging depth can be regarded as sufficiently uniform between the two bands for characterizing the GC population down to $M_{\mathrm{g}} \leq -6.2$.

Using this selection procedure on 45 sample galaxies produces a catalog of 12,969 GC candidates with half-light radii in the range $1 \lesssim r_{\mathrm{h}} \lesssim 10$~pc. From this catalog, we further define a magnitude-limited subsample of 10,871 GC candidates in 41 galaxies that satisfy the adopted magnitude cut. Unless otherwise stated, analyses based on our primary sample use this magnitude-limited subsample.

\subsection{Comparison with ACSVCS}

\begin{figure}
\begin{center}
\includegraphics[width=0.45\textwidth]{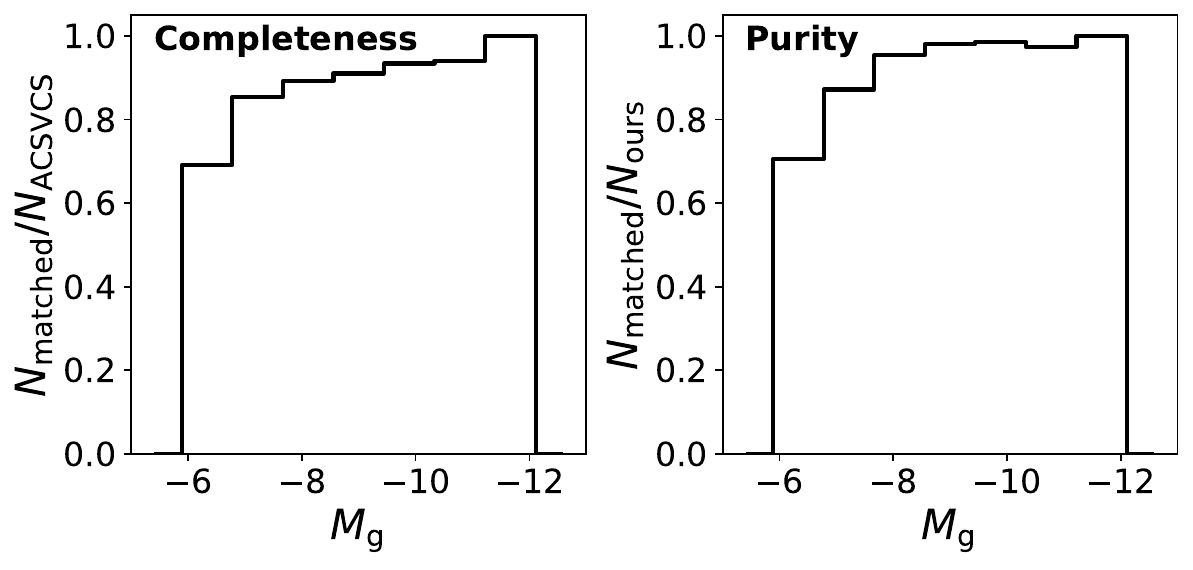}
\end{center}
\caption{Completeness (left) and purity (right) of our GC selection as a function of absolute $g$-band magnitude for 100 ACSVCS galaxies, based on cross-matching our GC candidates to the published ACSVCS GC catalog. Completeness is defined as $N_{\mathrm{matched}}/N_{\mathrm{ACSVCS}}$ and purity as $N_{\mathrm{matched}}/N_{\mathrm{ours}}$, where $N_{\mathrm{matched}}$ is the number of cross-matched GCs, $N_{\mathrm{ACSVCS}}$ the number of GC candidates in the ACSVCS catalog, and $N_{\mathrm{ours}}$ the number of GC candidates selected in this work. }
\label{fig:selection_ref_ratio}
\end{figure}

\begin{figure}
\begin{center}
\includegraphics[width=0.45\textwidth]{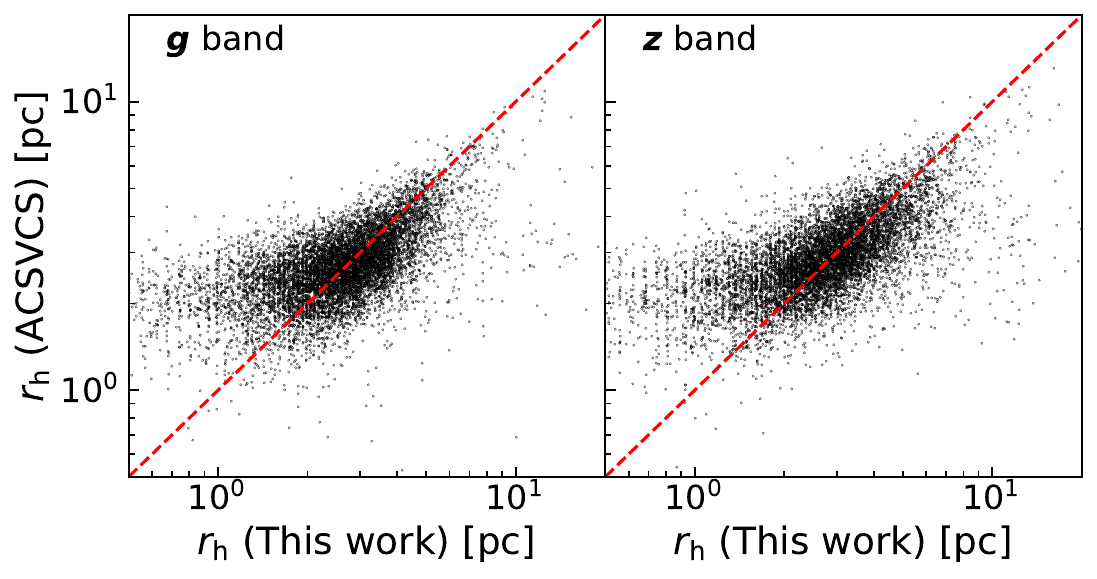}
\end{center}
\caption{Comparison between the $r_{\mathrm{h}}$ measurements derived in this study using \textsc{ishape} and those obtained in the ACSVCS using \textsc{kingphot}. The left and right panels display the measurements in the $g$ and $z$ bands, respectively. The red dashed lines indicate the one-to-one relation.}
\label{fig:rh_compare}
\end{figure}

To validate the reliability of our GC selection and structural measurements, we reprocessed imaging data for the 100 ACSVCS galaxies \citep{2004ApJS..153..223C} and compared the resulting catalog with the published ACSVCS GC catalog \citep{2009ApJS..180...54J}. Relative to ACSVCS GC candidates with high membership probability ($p_{\mathrm{GC}}>0.9$) and within our adopted magnitude limit, our pipeline achieves a completeness of 86\%, i.e. it successfully recovers 86\% of the reference GCs. The resulting sample has a purity of 88\%, which means that 88\% of the objects selected based on our selection method are confirmed as GCs by the ACSVCS catalog (Figure~\ref{fig:selection_ref_ratio}). In computing these metrics, we additionally exclude the sources that would be classified as foreground stars according to the criteria applied to our primary sample (Section~\ref{subsubsec:star_removal}). As shown in Figure~\ref{fig:selection_ref_ratio}, both the completeness and the purity of the sample exhibit a general increase as a function of the source brightness.

In Figure~\ref{fig:rh_compare}, we present a comparison between our half-light radius $r_{\mathrm{h}}$ and the measurements from ACSVCS \citep{2005ApJ...634.1002J}. The $r_{\mathrm{h}}$ values are in good agreement in both $g$ and $z$ bands, with a modest systematic offset toward smaller radii for the most compact objects. This offset is plausibly attributable to methodological differences, including the adoption of different independent reduction procedures and different two-dimensional profile fitting algorithms (\textsc{ishape} in this work versus \textsc{kingphot} in \citealt{2005ApJ...634.1002J}). Overall, the consistency in both the GC identification and the size measurements supports the robustness of our analysis. 

\subsection{Control Fields}
\label{subsubsec:control_field}

The dominant sources of contamination in the GC sample are background galaxies. To validate our GC selection method and to quantify the fraction of background galaxies in our GC catalog, we test our approach with control fields, using archival ACS/WFC observations with exposure times comparable to, or deeper than those of our science images. The control fields are divided into two groups: (i) the control fields used in ACSVCS, observed in the F475W and F850LP bands with  $t_{\mathrm{exp}} \approx 1200$ to $2100$~s (``shallow''), and (ii) blank, high Galactic latitude fields observed in the F435W and F814W bands with $t_{\mathrm{exp}}=5205$~s (``deep''). The control fields are summarized in Table~\ref{tab:control_fields}.

\begin{table}
\centering
\begin{tabular*}{\columnwidth}{@{\extracolsep{\fill}}l c c}
\hline\hline
RA (J2000) & Dec (J2000) & HST Program ID \\
\hline
\multicolumn{3}{c}{shallow exposures} \\
\hline
04:40:44.48 & $-$45:44:21.24 & 9488 \\
12:10:53.82 & +39:14:06.33  & 9488 \\
02:17:20.85 & $-$04:44:41.58 & 9488 \\
12:25:51.14 & +00:04:08.60  & 9488 \\
02:06:33.85 & +20:53:13.36  & 9488 \\
12:10:33.95 & +39:35:22.63  & 9575 \\
09:54:35.32 & +69:49:10.54  & 9575 \\
\hline
\multicolumn{3}{c}{deep exposures} \\
\hline
17:39:51.74 & +68:57:53.27 & 17154 \\
17:40:25.89 & +68:59:07.11 & 17154 \\
\hline
\end{tabular*}
\caption{Summary of control fields used in this study. The control fields are divided into shallow and deep observations based on their respective exposure times.}
\label{tab:control_fields}
\end{table}

We treat the shallow control fields as representative of the imaging depth for the nearby galaxies (adopting $D=17$~Mpc) and the deep control fields as representative of the more distant galaxies (adopting $D=32$~Mpc). For deep control fields, we derive the magnitude of the $g$ (F475W) band from the F435W band using the conversion relation described in the Appendix~\ref{app:mag_conversion}).

\begin{figure}
\begin{center}
\includegraphics[width=0.45\textwidth]{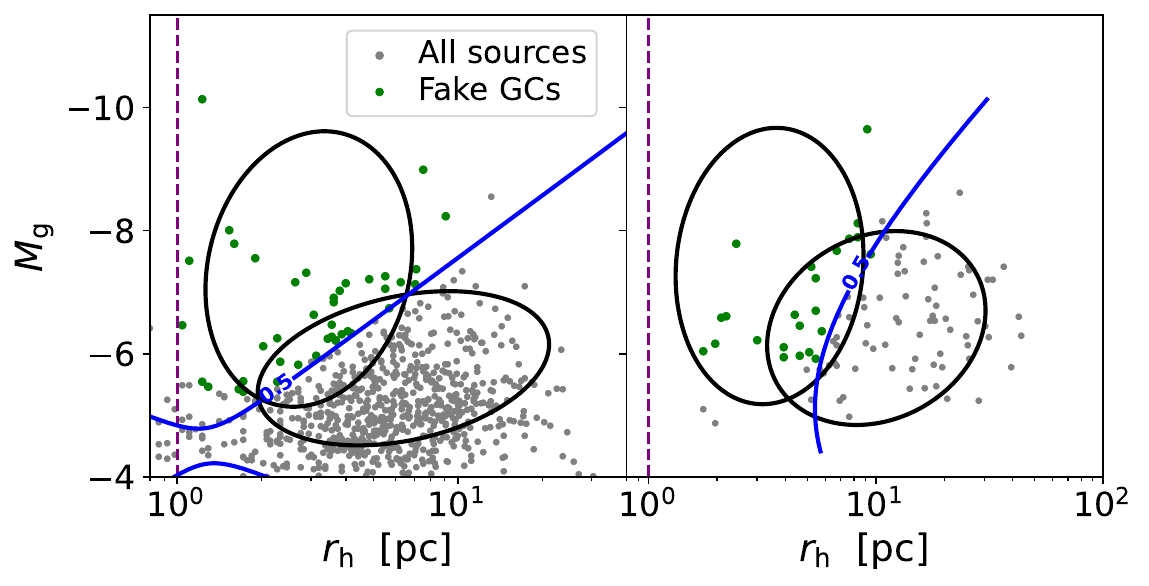}
\end{center}
\caption{Same as Figure~\ref{fig:gmm_fitting}, but for the control fields. The left panel presents the results for the shallow control fields (adopting $D=17$~Mpc), and the right panel shows the results for the deep control fields (adopting $D=32$~Mpc). Gray points denote all detected sources (after CI and color selection), whereas green points indicate sources that are misclassified as GC candidates by our selection criteria (i.e., ``fake GCs''). The over-plotted curves represent the GMM models employed in the GC selection procedure.
}
\label{fig:control_field}
\end{figure}

We process the control fields with the identical pipeline and selection criteria used for the science fields. Figure~\ref{fig:control_field} shows the resulting classifications, in the same format as Figure~\ref{fig:gmm_fitting}. In both the shallow (left panel) and deep (right panel) fields, the vast majority of detections are classified as background galaxies. The mean number of GC candidates (fake) is $\sim 7$ per shallow field and $\sim 13$ per deep field, implying a negligible contamination fraction relative to the hundreds of GC candidates typically identified in our sample galaxies. 

\section{Results and discussion}
\label{sec:results}

In this section, we investigate the global properties of GC systems derived from our ACS/WFC imaging analysis. Our magnitude-limited primary analysis sample consists of 41 galaxies described in Section~\ref{subsubsec:mag_comple_cut}. For selected analyses, we additionally include 100 ACSVCS galaxies and 41 ACSFCS galaxies (of 43 in total; see Section~\ref{subsec:galaxy_sample}), processed with the same pipeline, to improve statistical robustness and broaden the range of host galaxy parameters. The specific galaxy sample adopted for each analysis is stated in the corresponding subsection.

\subsection{GC color distribution}
\label{subsubsec:color_distri}

\begin{figure*}
\begin{center}
\includegraphics[width=1\textwidth]{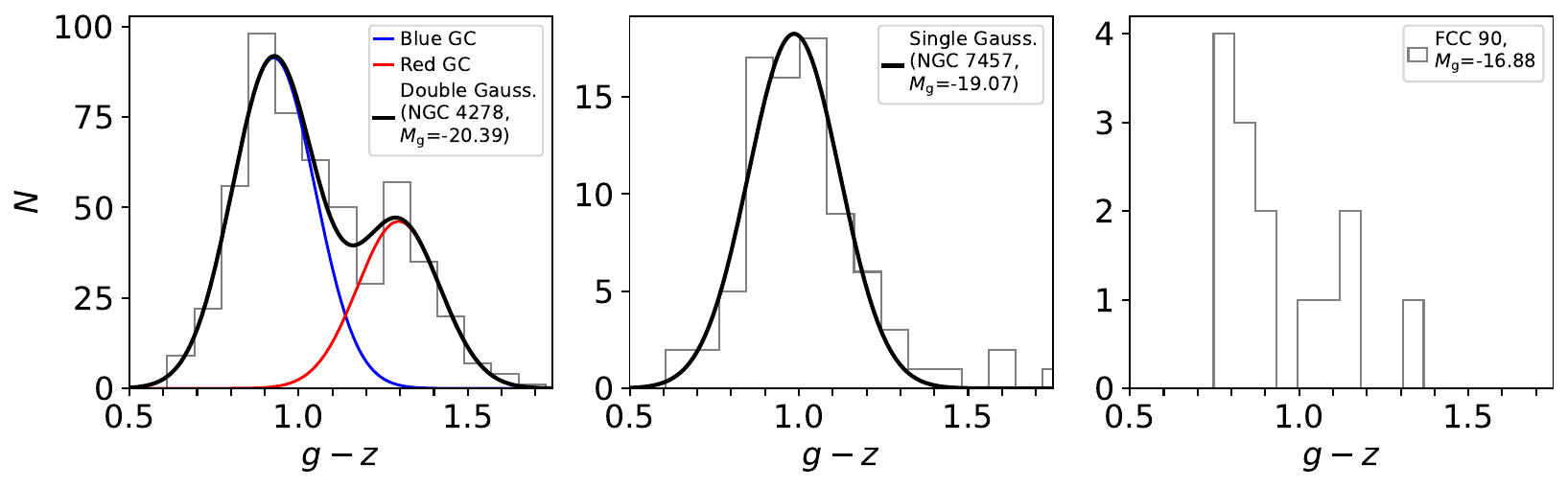}
\end{center}
\caption{
Representative examples of GC $(g-z)$ color distributions for three galaxies, illustrating a bimodal system (left), a unimodal system (middle), and a galaxy with too few GC candidates for reliable fitting (right). Gray histograms show the observed color distributions, while solid curves indicate the best-fitting Gaussian models selected using the BIC (see the text). For the bimodal system, blue and red curves represent the blue and red GC subpopulations, respectively. The host galaxy name and absolute magnitude $M_{\mathrm{g}}$ are labeled in each panel.
}
\label{fig:color_ditri_examples}
\end{figure*}

GCs in massive early-type galaxies frequently exhibit bimodal color distributions, commonly interpreted as metal-poor (blue) and metal-rich (red) subpopulations \citep[e.g.,][]{1998ApJ...501..554C,2001AJ....121.2974L,2001AJ....121.2950K,2006ApJ...636...90H,2006ApJ...639...95P}. 

For each galaxy in our combined sample, we construct a $(g-z)$ color histogram of the GC candidates using an ``optimal'' bin width, $h = 2\ \mathrm{IQR}\ n^{-1/3}$, where $\mathrm{IQR}$ is the overall interquartile range of the color distribution and $n$ is the number of GC candidates \citep{7c1da501-0e15-31f9-9375-0bebc9c930d1}. We fit each distribution with (i) a single Gaussian and (ii) a two-component, homoscedastic Gaussian mixture model, in which the two Gaussian components are constrained to share the same variance. This assumption reduces the number of free parameters and improves the robustness of the fit for systems with relatively noisy or sparsely sampled color distributions. The color distribution is classified as bimodal when the two-component model yields a smaller Bayesian information criterion (BIC) than the single-Gaussian fit. Otherwise, the GC color distribution is classified as unimodal.

In total, 98 galaxies exhibit bimodal GC color distributions, while 68 show unimodal distributions. For 16 galaxies, the number of GC candidates is insufficient for a stable fit, and therefore we do not assign a modality classification. Figure~\ref{fig:color_ditri_examples} presents representative examples of a bimodal GC system, a unimodal GC system, and a galaxy with too few GC candidates for reliable fitting.

To investigate how the GC color distribution depends on host galaxy luminosity, we bin galaxies by absolute $g$-band magnitude ($M_g$), with a bin width of 1 mag. Within each $M_g$ bin, we combine the GC candidates from all galaxies in that bin to form a composite $g-z$ distribution. We apply the same procedure to the ACSVCS and ACSFCS galaxies to improve the statistical precision and to extend the analysis to lower luminosities. Each composite distribution is modeled using the single-Gaussian and two-component homoscedastic GMM framework adopted for individual galaxies. For comparisons across luminosity bins, the best-fitting model in each bin is normalized by (i) the number of galaxies contributing to that bin and (ii) the color-bin width, such that the resulting curves represent the mean number of GCs per galaxy per unit color.

\begin{figure*}
\begin{center}
\includegraphics[width=1\textwidth]{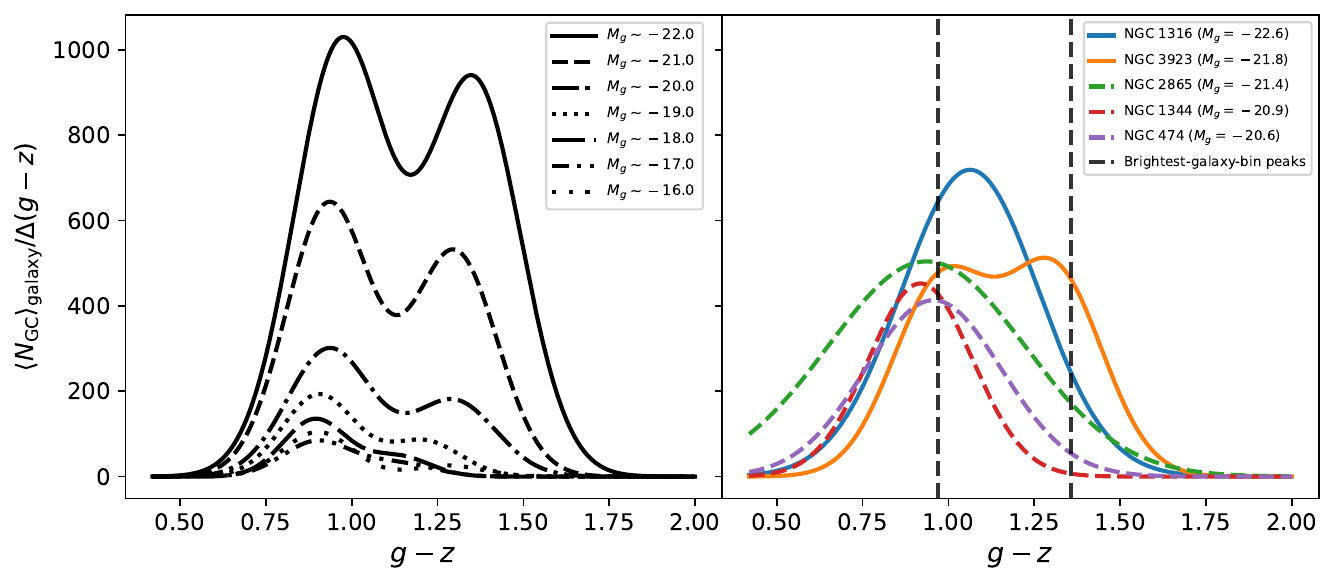}
\end{center}
\caption{
{\bf Left:} Composite GC $(g-z)$ color distributions constructed in 1-mag bins of host-galaxy absolute $g$-band magnitude ($M_{\mathrm{g}}$). Each fitted curve is normalized by the number of galaxies in the bin and by the color-bin width, and therefore represents the mean number of GCs per galaxy per unit color. Line styles distinguish different $M_{\mathrm{g}}$ bins.  {\bf Right:} GC $(g-z)$ color distributions for individual shell galaxies, shown for comparison with the luminosity-binned composites. Vertical dashed lines indicate the blue and red peaks inferred for the brightest $M_{\mathrm{g}}$ bin in the left panel.}
\label{fig:color_ditri_gal_mag_bin}
\end{figure*}

The luminosity-binned composite color distributions are shown in the left panel of Figure~\ref{fig:color_ditri_gal_mag_bin}. Relative to the ACSVCS analysis of \citet{2006ApJ...639...95P}, we find a higher blue peak amplitude than red peak amplitude in the brightest bin ($-22.5 \leq M_{\mathrm{g}} < -21.5$). This difference is expected given that our brightest bin combines ACSVCS galaxies with more distant luminous galaxies. Because red GCs are more centrally concentrated than blue GCs \citep[e.g.,][]{2011ApJ...728..116L,2025ApJS..276...34L}, a fixed angular field of view samples different physical sizes as a function of distance. For ACSVCS galaxies at distance of $16.5$~Mpc, the ACS/WFC footprint preferentially probes the inner regions (where red GCs contribute more strongly), whereas for more distant galaxies the same footprint covers a larger physical area that includes a higher fraction of blue GCs. We therefore interpret the enhanced blue peak amplitude in the brightest bin as a field-of-view (aperture) effect driven by distance-dependent spatial sampling.

Across the full luminosity range, the composite color distributions show the consistent trend reported in previous studies \citep[e.g.,][]{2006ApJ...639...95P}. The high-luminosity galaxies typically exhibit bimodal color distributions, while the fraction of the red component decreases toward lower luminosities, and the distributions become predominantly unimodal. In the context of common interpretations, the red and blue GC subpopulations in massive galaxies are often associated with in-situ, metal-rich GCs, and accreted, metal-poor GCs, respectively  \citep[e.g.,][]{1997AJ....113.1652F,1998ApJ...501..554C,2006ARA&A..44..193B,2008ApJ...681..197P,2025ApJS..276...34L} . For low-mass galaxies, the observed color distributions are dominated by bluer GCs, which can include a substantial in-situ population. Hierarchical models predict contributions from both in-situ and accreted clusters to the blue population, with a larger in-situ contribution in lower-mass galaxies \citep{2019MNRAS.488.5409C}. The lower metallicities of these hosts naturally produce bluer in-situ GCs, whereas those formed in more massive hosts are typically redder. Moreover, lower luminosity host galaxies accrete fewer ex-situ satellites and GCs \citep[e.g.,][]{2016MNRAS.458.2371R, 2022MNRAS.515.3938S}, and thus the ex-situ component is likely weak or absent.

Our sample includes five shell galaxies (NGC~474, NGC~1316, NGC~1344, NGC~2865 and NGC~3923). Their color distributions are shown in the right panel of Figure~\ref{fig:color_ditri_gal_mag_bin}. Although these five shell galaxies are relatively luminous ($M_{\mathrm{g}} \lesssim -20.5$), the color distributions of four of them (NGC~1316, NGC~474, NGC~1344, and NGC~2865) are classified as unimodal. This is broadly consistent with previous studies. A wide-field imaging study of NGC 1316 indicates a broad, largely unimodal GC color distribution with evidence of an intermediate-age component \citep{2012AA...543A.131R}. Using deep imaging from the MATLAS survey, \citet{2017ApJ...835..123L} found that NGC 474 has a lower fraction of red GCs than typical galaxies at similar luminosity.

One interpretation of unimodal or weakly bimodal color distributions in shell galaxies is that recent or intermediate-age GC populations can populate the color gap and thereby reduce the contrast between the blue and red peaks. Under passive evolution, such intermediate-color GCs would redden over time and could move closer to the locus of old red GCs. NGC~3923 illustrates a case in which the fitted peaks are more closely spaced than in the corresponding luminosity bin of the left panel, which may be consistent with (but does not uniquely require) an additional intermediate-color component.

Finally, the shell galaxies shown in the right panel of Figure~\ref{fig:color_ditri_gal_mag_bin} exhibit systematically lower total GC counts compared to the luminosity-binned mean values shown in the left panel. In terms of the GC specific frequency, $S_N$ (the number of GCs normalized by the host-galaxy luminosity), this behavior is qualitatively consistent with the U-shaped $S_N$--luminosity relation of early-type galaxies, in which intermediate-luminosity systems have relatively low $S_N$ compared to dwarfs and giant ellipticals \citep[e.g.,][]{2007ApJ...670.1074M, 2008ApJ...681..197P, 2010MNRAS.406.1967G, 2019ApJ...875..156L}. If shell galaxies preferentially arise from mergers involving intermediate-luminosity progenitors, then lower GC counts at the present-day luminosities would be expected under this framework.

\subsection{GC color-magnitude relation}

\begin{figure}
\begin{center}
\includegraphics[width=0.45\textwidth]{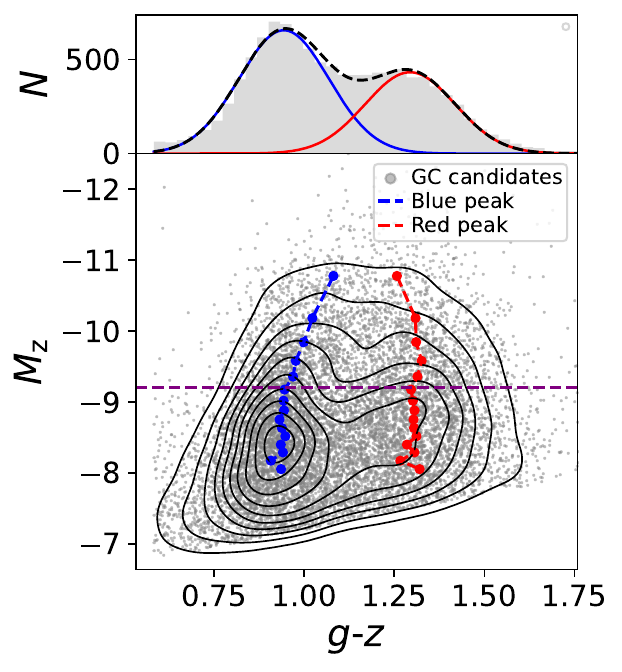}
\end{center}
\caption{Magnitude-color diagram for GC candidates in our primary analysis sample (gray points). Blue and red dashed lines illustrate the respective trends for the blue and red GC subpopulations, derived from double-Gaussian fitting within individual magnitude bins. A distinct ``blue tilt''---characterized by a color-magnitude trend where brighter blue GCs become progressively redder---is clearly visible at the bright end. The upper panel displays the projected total color distribution as a histogram, overlaid with the overall double-Gaussian best-fit.}
\label{fig:blue_tilt_all}
\end{figure}

Early-type galaxies exhibit a well-established correlation between integrated color and luminosity \citep[e.g.,][]{2004ApJ...608..752B, 2004ApJ...600..681B, 2017ApJ...836..120R}. However, an analogous correlation is not observed for GCs. Figure~\ref{fig:blue_tilt_all} shows the $(g-z)$ color versus absolute $z$-band magnitude ($M_z$) for GC candidates in our primary analysis sample, with contours indicating the number density. To characterize the color--magnitude relation, we divide the GC candidates into equal-number bins in $M_z$ and fit the $(g-z)$ distribution in each bin with a two-component GMM. The blue and red dots connected by dashed lines in Figure~\ref{fig:blue_tilt_all} trace the fitted $(g-z)$ peaks (blue and red dots) of the two components as a function of $M_z$. The blue component exhibits a systematic shift to redder $(g-z)$ at brighter magnitudes for $M_z<-9.2$, whereas the red component shows no statistically significant trend over the same range. This phenomenon is commonly designated as the \emph{blue tilt}, which is hypothesized to arise from a combination of self-enrichment and an underlying mass--metallicity relation operating in the most massive, metal-poor (blue) GCs \citep{2008AJ....136.1828S}. Alternatively, the blue tilt may reflect the mass--metallicity relation of GC-forming galaxies. In this scenario, the most massive clusters preferentially form in more massive, metal-rich progenitors with larger gas reservoirs, producing the trend without requiring GC self-enrichment \citep{2018MNRAS.480.2343C}. Red GCs, however, form later in more massive hosts with sufficient gas to populate the full cluster mass range, so no comparable red tilt is expected.

The upper panel of Figure~\ref{fig:blue_tilt_all} shows the color distribution of the same GC candidates. The mean color for blue and red subpopulations are $(g-z)_{\text{blue}} \sim 0.943$ and $(g-z)_{\text{red}} \sim 1.294$, which are cosistent with previous studies \citep[e.g.][]{2006ApJ...639...95P}. 

\subsection{Color gradients of GC systems}
\label{subsubsec:color_gradients}

\begin{figure*}
\begin{center}
\includegraphics[width=1\textwidth]{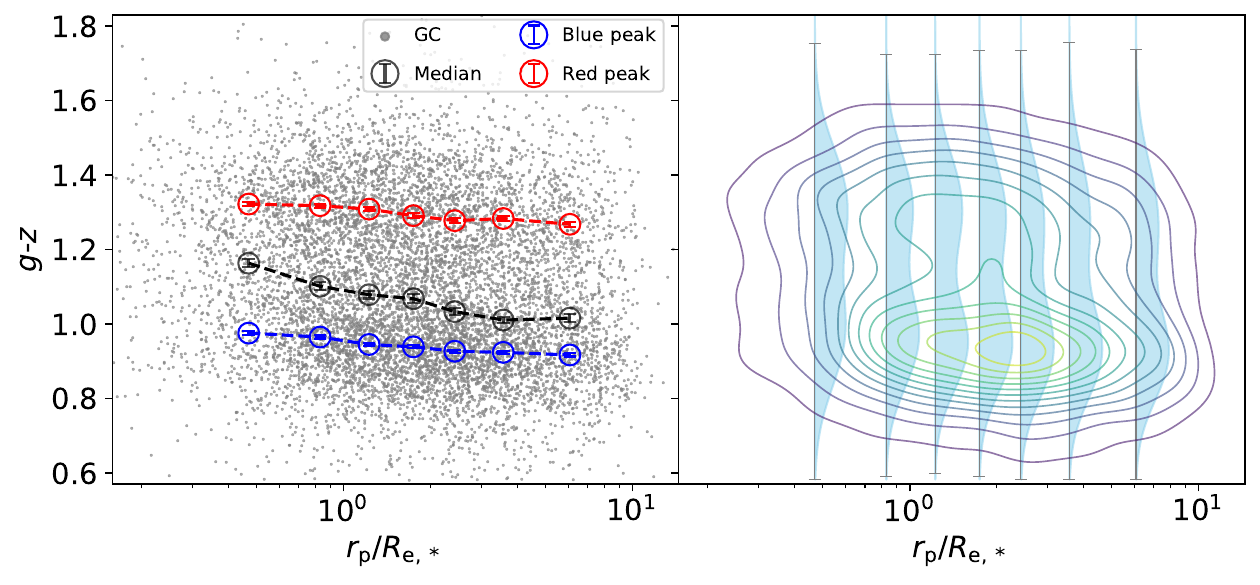}
\end{center}
\caption{Radial profiles of GC colors and distributions, excluding shell galaxies. Left panel: GC color ($g-z$) as a function of projected galactocentric radius normalized by the host galaxy effective radius ($r_p/R_{\mathrm{e,*}}$), with individual GCs plotted as gray points. Blue and red open circles denote the respective color peaks of the blue and red GC subpopulations, derived from double-Gaussian fits in radial bins; error bars reflect the standard errors of the fitted peaks, computed as $\sigma / \sqrt{N f}$, where $\sigma$ is the standard deviation, $N$ is the cluster count within the bin, and $f$ is the fractional weight of the corresponding Gaussian component. The black dashed line marks the median color of the total GC population per bin, with errors estimated via bootstrap resampling. Right panel: Projected GC number density displayed as a contour map, overlaid with the double-Gaussian color profiles for each radial bin. For visual clarity, these radial profiles are normalized to a uniform horizontal scale. Gray shaded regions indicate the global $3\sigma$ boundaries of the overall double-Gaussian fits.}
\label{fig:color_gradient_all}
\end{figure*}

Throughout the remainder of this paper, we use $R_{\mathrm{e,*}}$ to denote the stellar effective radius of the host galaxy. The left panel of Figure~\ref{fig:color_gradient_all} shows the $g-z$ colors of GC candidates as a function of their normalized galactocentric distances ($r_{\mathrm{p}}/R_{\mathrm{e,*}}$). To improve statistics, we combine GCs from 36 galaxies into a single composite system,  excluding shell galaxies because they show distinct color distributions (Section~\ref{subsubsec:color_distri}). Each radius is divided by the $R_{\mathrm{e,*}}$ of its own host, before combining the candidates into seven equal-number bins, hence allowing comparison on a common relative galaxy scale. The corresponding color distributions are shown in the right panel of Figure~\ref{fig:color_gradient_all}. In each bin, the black open circles denote the median color of GCs in this bin, while the red and blue open circles indicate the the peaks of the red and blue subpopulations. All populations exhibit negative radial color gradients, i.e., GCs in the central regions are systematically redder.

\begin{figure}
\begin{center}
\includegraphics[width=0.45\textwidth]{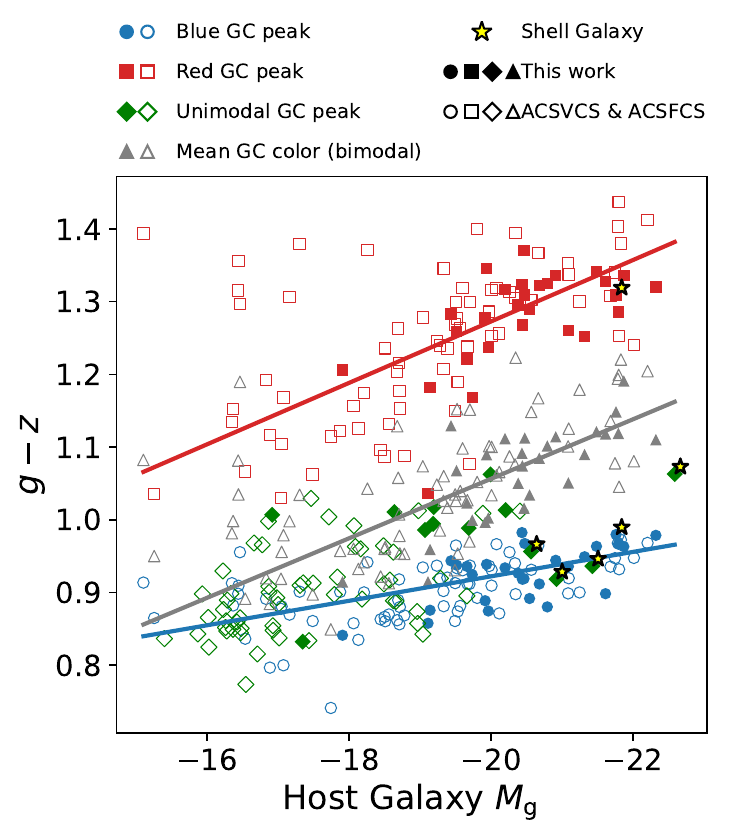}
\end{center}
\caption{Relation between the mean GC colors ($g-z$) and host galaxy absolute magnitude $M_{\mathrm{g}}$. Blue dots, red squares, and green diamonds represent the blue and red peaks from Gaussian Mixture Modeling (GMM) fits, and unimodal GC color peaks. Gray triangles indicate the mean color of the combined blue and red GC populations within bimodal systems. Shell galaxies are further highlighted by yellow star symbols overplotted on their corresponding data points. Filled symbols denote measurements from the sample galaxies analyzed in this work, whereas open symbols represent galaxies from the ACSVCS and ACSFCS. Solid lines illustrate the best-fit relations for the blue and red GC subpopulation peaks, as well as the total mean color of the bimodal systems.
}
\label{fig:gc_color_gal_mag}
\end{figure}

We quantify the radial color variation using the logarithmic color gradient
\begin{equation}
G_{g-z} \equiv \frac{\Delta (g-z)}
{\Delta \log (r_{\mathrm{p}}/R_{\mathrm{e,*}})}.
\end{equation}
Linear regressions to the blue and red GC color peaks yield color gradients of $G_{g-z,\mathrm{blue}}=-0.056\pm0.006$ and $G_{g-z,\mathrm{red}}=-0.053\pm0.007$, respectively, where the quoted uncertainties are the $1\sigma$ fitting errors. The gradients of the two GC subpopulations are consistent with each other and broadly agree with those reported in previous studies \citep[e.g.,][]{2011ApJ...728..116L,2022ApJ...926..149W}.

In addition, fitting the median $g-z$ color of GCs in each bin (black filled circles in Figure~\ref{fig:color_gradient_all}) yields a steeper gradient for the full GC population, $G_{g-z,\mathrm{all}} = -0.137 \pm 0.018$. The difference is expected because the relative fraction of blue and red GCs varies with the galactocentric distance. Blue GCs are generally more spatially extended and therefore contribute increasingly at large galactocentric distances.

The limited field of view of ACS/WFC does not always capture the full spatial extent of the galaxies, especially for massive galaxies. As a result, mean or median GC colors derived from ACS/WFC images can, in principle, be biased by the presence of negative radial color gradients.

\citet{2011ApJ...728..116L} estimated a preliminary color correction of $\Delta(g - z) = 0.046$~mag for M87 ($M_{\mathrm{g}} \sim -21.79$, $d \sim 16.5$~Mpc) to convert the mean GC color measured within the ACS/WFC footprint to that at one effective radius of the entire GC system. Because a substantial fraction of the galaxies in this work lie at distances greater than that of M87, the corresponding corrections are expected to be even smaller. We therefore adopt uncorrected mean GC colors in the subsequent analysis.

Based on the fits to the color distributions of individial GC systems (see Section~\ref{subsubsec:color_distri}), we examine how the mean colors of GCs vary with the luminosities of their host galaxies (Figure~\ref{fig:gc_color_gal_mag}). Because the galaxies in our sample are, on average, more luminous, we also include the measurements of ACSVCS and ACSFCS galaxies (the open symbols) to extend the dynamic range to lower-luminosity galaxies. The red, blue, and gray lines show linear fits to the colors of red peak, blue peak and the mean GC color, respectively (considering only bimodal systems). The corresponding slopes are $-0.043 \pm 0.006$, $-0.017  \pm 0.002$, and $-0.041 \pm 0.005$, respectively. For comparison, \citet{2006ApJ...639...95P} obtained slopes of approximately $-0.058$ for the red GCs and $-0.013$ for the blue GCs from ACSVCS composite GC color distributions binned by host-galaxy absolute $B$-band magnitude ($M_B$). 

Overall, red GCs exhibit a substantially steeper relation between GC color and galaxy luminosity than the blue GCs, consistent with a stronger dependence of red GC color on host galaxy luminosity.

\begin{figure*}
\begin{center}
\includegraphics[width=0.9\textwidth]{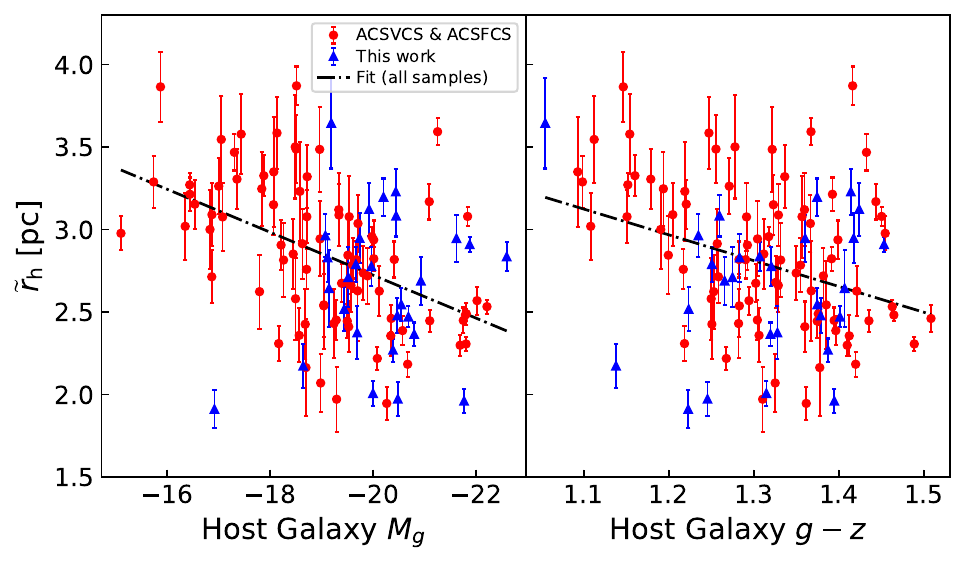}
\end{center}
\caption{\textbf{Left:} Median GC half-light radius, $\widetilde{r}_{\mathrm{h}}$, as a function of host galaxy absolute $g$-band magnitude, $M_{\mathrm{g}}$. Red circles represent galaxies from the ACSVCS and ACSFCS, while blue triangles denote galaxies from our sample. Both datasets are restricted to systems hosting at least 30 GC candidates and lying within $D\leq27.5$~Mpc. Error bars indicate the $1\sigma$ uncertainties on $\widetilde{r}_{\mathrm{h}}$ derived through bootstrap resampling. GC physical sizes have been corrected for the distance-dependent measurement bias established through mock tests (see Appendix~\ref{app:mock_test}). The black dash-dotted line shows the best-fitting relation for the combined dataset, indicating that GCs in fainter host galaxies tend to have larger median sizes. \textbf{Right:} Same as the left panel, but plotted against host galaxy color, $g-z$. For galaxies in our sample covered by the DESI Legacy Imaging Surveys, $g-z$ is calculated directly from the DESI photometry. For galaxies outside the DESI footprint, $g-z$ is estimated from the empirical $M_{\mathrm{B}}$--$(g-z)$ relation defined by the red sequence of ACSVCS galaxies with DESI photometry.}
\label{fig:median_rh_mag_color}
\end{figure*}

\subsection{Global Dependence of GC Half-light Radius on host properties}
\label{subsec:gc_rh}

The half-light radius, $r_{\mathrm{h}}$, is a fundamental structural parameter of GCs that characterizes their physical scale and, indirectly, their dynamical state. Observationally, most GCs have $r_{\mathrm{h}}$ values of a few parsecs, with a typical range of $r_{\mathrm{h}} \sim 2$--3~pc \citep[e.g.,][]{2001AJ....121.2950K, 2004A&A...416..917G, 2005ApJ...634.1002J, 2010arXiv1012.3224H}. Nevertheless, systematic variations in GC sizes have been reported. For example, \cite{2005ApJ...634.1002J} found that $r_{\mathrm{h}}$ can depend on multiple parameters, including the luminosity and color of the host galaxy, as well as the projected galactocentric distance and color of individual GC. These results suggest that GC sizes are not set by a single universal scale. Instead, they may retain information on both their formation environment and subsequent dynamical evolution.

Based on ACS/WFC imaging, we measure GC $r_{\mathrm{h}}$ for galaxies out to distances of $\sim40$~Mpc in this work. The high spatial resolution of ACS/WFC ($\sim0\farcs05$ pixel$^{-1}$) enables structural parameters to be derived for marginally resolved GCs even at these distances. However, the finite instrumental resolution introduces distance-dependent biases in the measurements of sizes. GCs become increasingly poorly resolved with increasing distance. To quantify and correct this bias, we generate artificial GC sources with predetermined intrinsic $r_{\mathrm{h}}$ values, insert them into the science images, and measure their sizes using the same procedure applied to the real data (see Appendix~\ref{app:mock_test}). We then use these tests to determine the systematic offset in $r_{\mathrm{h}}$ as a function of distance and apply the corresponding correction. All $r_{\mathrm{h}}$ measurements used below have been corrected for this distance-dependent bias.

We focus on the \emph{global factor} introduced by \citet{2005ApJ...634.1002J}, namely the dependence of the characteristic GC size within a galaxy on the global properties of its host. To ensure that the median GC half-light radius, $\widetilde{r}_{\mathrm{h}}$, is robustly determined, we restrict the analysis to galaxies hosting at least 30 GC candidates. Motivated by the mock tests described above, we further limit our sample to galaxies within $D \le 27.5$~Mpc, for which the distance-dependent size-bias correction remains well behaved. After applying these criteria, the combined sample contains 28 galaxies from our sample and 85 galaxies from ACSVCS and ACSFCS, yielding a total of 113 galaxies.

Figure~\ref{fig:median_rh_mag_color} shows $\widetilde{r}_{\mathrm{h}}$ as a function of host galaxy luminosity, represented by the absolute $g$-band magnitude $M_{\mathrm{g}}$ in the left panel, and host galaxy color, $g-z$, in the right panel. Blue triangles denote galaxies from our sample, while red circles represent galaxies from the ACSVCS and ACSFCS. Two galaxies in the combined sample, FCC~249 ($M_{\mathrm{g}}=-18.78$, $\widetilde{r}_{\mathrm{h}}=4.64$~pc) and FCC~193 ($M_{\mathrm{g}}=-19.66$, $\widetilde{r}_{\mathrm{h}}=4.84$~pc), have comparatively large median GC half-light radii and fall outside the plotting range adopted in Figure~\ref{fig:median_rh_mag_color}. The origin of their unusually large median GC sizes remains unclear and warrants further investigation.

We find a clear correlation between $\widetilde{r}_{\mathrm{h}}$ and host galaxy luminosity. GCs in less luminous galaxies tend to have systematically larger median sizes, possibly because the weaker tidal fields and lower-density environments of low-luminosity galaxies allow their GCs to retain larger characteristic half-light radii. The trend is driven mainly by the lower-luminosity ACSVCS and ACSFCS galaxies. A linear fit to the combined dataset gives
\begin{equation}
\widetilde{r}_{\mathrm{h}}
=
(0.130\pm0.023)\,M_{\mathrm{g}}
+
(5.327\pm0.436),
\end{equation}
where $\widetilde{r}_{\mathrm{h}}$ is expressed in parsecs. GC sizes also increase with galactocentric radius, so the fact that ACS/WFC covers more central fields may contribute to this relation. Adopting the all-GC logarithmic radial slope of 0.09 measured by \citet{2005ApJ...634.1002J} for ACSVCS early-type galaxies, together with a S\'ersic GC profile ($n=2$, $R_{\mathrm{e,GC}}=3R_{\mathrm{e,*}}$), we model the effect of radial sampling and correct the median GC sizes using each galaxy's distance and ACS/WFC footprint. We find that the coverage correction reduces the slope for these 113 galaxies from $0.130\pm0.023$ to $0.078\pm0.025$~pc~mag$^{-1}$. Although correcting for radial sampling weakens the relation, an intrinsic dependence still remain. This result should nevertheless be interpreted with caution, since the correction assumes a common radial gradient in GC size for all galaxies and the observed relation is driven mainly by lower-luminosity galaxies.

A similar dependence is observed when $\widetilde{r}_{\mathrm{h}}$ is considered as a function of host galaxy $g-z$ color, as shown in the right panel of Figure~\ref{fig:median_rh_mag_color}. For galaxies in our sample that lie within the footprint of the DESI Legacy Imaging Surveys, we calculate $g-z$ directly from the DESI $g$- and $z$-band photometry. For galaxies without DESI photometric coverage, we estimate $g-z$ using the empirical $M_{\mathrm{B}}$--$(g-z)$ relation defined by the red sequence of ACSVCS galaxies for which DESI $g-z$ measurements are available. A linear fit to the combined sample yields
\begin{equation}
\widetilde{r}_{\mathrm{h}}
=
(-1.564\pm0.414)\,(g-z)
+
(4.844\pm0.547).
\end{equation}
For the full combined sample of 113 galaxies, the estimated intrinsic scatters about the magnitude and color relations are 0.43 and 0.45~pc, respectively.

Thus, redder and generally more luminous galaxies tend to host GCs with smaller characteristic half-light radii. Overall, the trends found for the combined galaxy sample are broadly consistent with the global GC size dependence reported by \citet{2005ApJ...634.1002J}.

\subsection{The spatial extension of the GC system}

GC systems trace the extended structure of galaxies and therefore provide a robust probe of their global spatial properties. We characterize the spatial extent of each GC system via its effective radius, $R_{\mathrm{e,GC}}$, defined as the projected radius that encloses half of the total GC population.

To measure $R_{\mathrm{e,GC}}$ for each galaxy, we model the projected radial distribution of GC candidates with a S\'ersic profile,
\begin{equation}
\Sigma(R \,|\, n, R_{\mathrm{e,GC}}, I_{\mathrm e}) =
I_{\mathrm{e}} \exp\left\{-b_n\left[\left(\frac{R}{R_{\mathrm{e,GC}}}\right)^{1/n} - 1\right]\right\},
\end{equation}
where $R \equiv R_{\mathrm{proj}}$ is the projected galactocentric distance, $n$ is the S\'ersic index, and $I_{\mathrm{e}}$ is the projected number density at $R_{\mathrm{e,GC}}$. The coefficient $b_n$ is defined such that $R_{\mathrm{e,GC}}$ encloses half of the total projected number of GCs. We adopt the approximation
\begin{equation}
b_n \simeq 2n - \frac{1}{3} + \frac{0.009876}{n}.
\end{equation}
Throughout, we assume circular symmetry and fit azimuthally averaged profiles. We therefore do not consider elliptical S\'ersic models with explicit angular dependence.

We constrain the model parameters $\boldsymbol{\theta} = (n, R_{\mathrm{e,GC}}, I_{\mathrm e})$ using a maximum-likelihood approach, explored via a Markov Chain Monte Carlo (MCMC) analysis implemented with the \textsc{emcee} ensemble sampler. Because the ACS/WFC footprint provides incomplete azimuthal coverage at a given projected radius, especially in the outer regions, we assign each GC candidate a weight $w_i$ to statistically correct the observed counts to the equivalent counts expected for complete azimuthal coverage. We then maximize the following effective coverage-corrected likelihood:
\begin{equation}
\begin{aligned}
\ln \mathcal{L}(\boldsymbol{\theta}) =
& \sum_i w_i \ln \left[2\pi R_i \Sigma(R_i \,|\, \boldsymbol{\theta})\right] \\
& - \int_{R_{\mathrm{1}}}^{R_{\mathrm{2}}}
2\pi R \Sigma(R \,|\, \boldsymbol{\theta})\,\mathrm{d}R ,
\end{aligned}
\end{equation}
where $R_{\mathrm{1}}$ and $R_{\mathrm{2}}$ are the inner and outer radial limits of the fitted GC sample, corresponding to the radial range effectively covered by the data. The integral is evaluated over this fitted radial range, while the weights correct the observed GC candidates for incomplete azimuthal coverage within the same range.

The weights $w_i$ are determined from the fractional areal coverage at the radius of each GC candidate. For each candidate, we define a circular annulus centered on the host galaxy and uniformly draw random points along the corresponding radius. The fraction of these points that fall within the image footprint defines the areal coverage fraction, $f_{\mathrm{cov}}(R_i)$, and the adopted weight is
\begin{equation}
w_i = \frac{1}{f_{\mathrm{cov}}(R_i)}.
\end{equation}
Thus, candidates located at radii with limited image coverage contribute more strongly to the likelihood, whereas candidates in nearly complete annuli have weights close to unity.

To eliminate the effects of severe incompleteness and source confusion in the central regions, we exclude GC candidates with $R/R_{\mathrm{e,*}} \leq 0.05$ from the fitting sample. At the large-radius end, we further restrict the sample to $R \leq 0.9\,R_{\mathrm{max}}$, where $R_{\mathrm{max}}$ is defined as the projected galactocentric distance of the outermost selected bright-half candidate before the radial cut, to limit the influence of large completeness weights and the associated statistical uncertainties near the image boundary. In addition, to ensure high completeness and uniform selection, we fit only the brighter half of the GC population ($M_{\mathrm{g}} \lesssim -7.2$; Section~\ref{subsubsec:mag_comple_cut}). The analysis includes both our sample galaxies and the ACSVCS/ACSFCS galaxies.

\begin{figure}
\begin{center}
\includegraphics[width=0.45\textwidth]{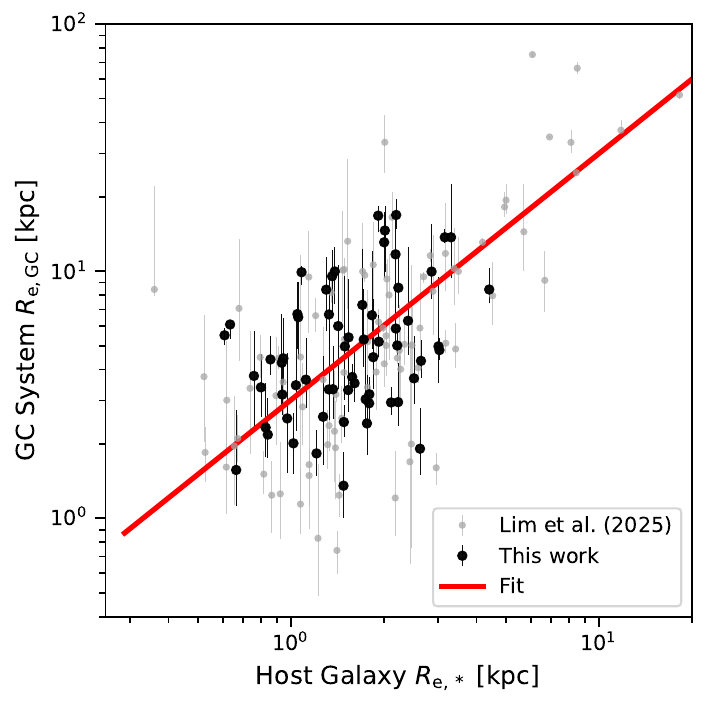}
\end{center}
\caption{Scaling relation between the effective radius of GC systems ($R_{\mathrm{e,GC}}$) and the stellar effective radius of their host galaxies ($R_{\mathrm{e,*}}$). Black filled circles represent our measurements, while gray points show galaxies supplemented from \citet{2025ApJS..276...34L}. For galaxies in common with \citet{2025ApJS..276...34L}, we adopt our own measurements; galaxies present only in our sample are also retained, and galaxies absent from our sample are supplemented with the measurements from \citet{2025ApJS..276...34L}. The red line shows the best-fitting relation.}
\label{fig:gc_gal_re}
\end{figure}

\begin{figure*}
\begin{center}
\includegraphics[width=0.9\textwidth]{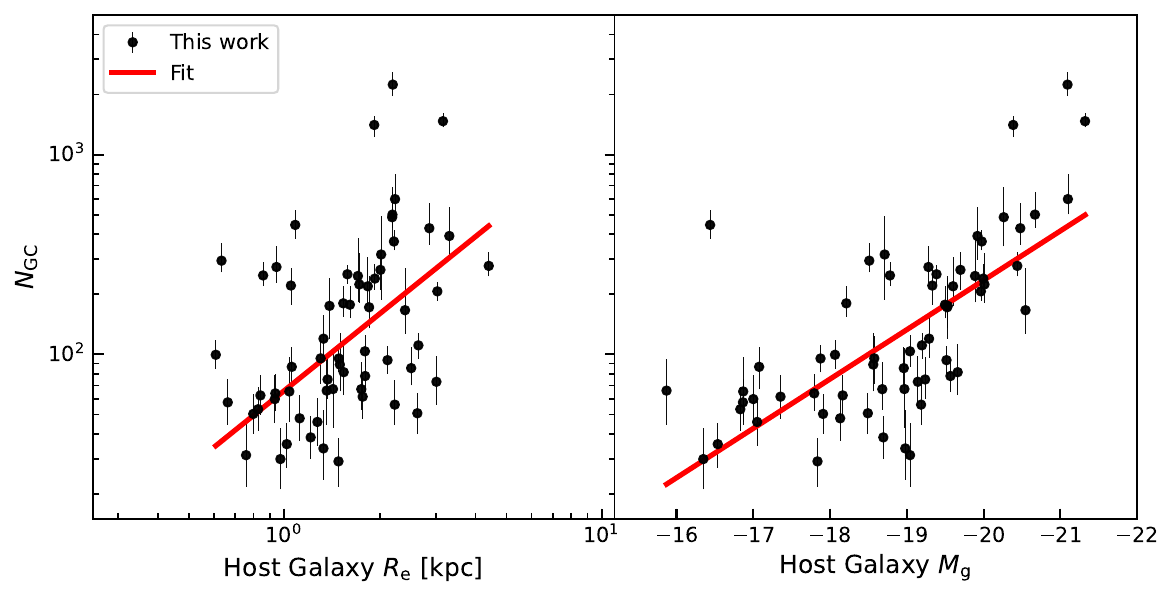}
\end{center}
\caption{Total number of GCs, $N_{\mathrm{GC}}$, as a function of host-galaxy stellar effective radius ($R_{\mathrm{e,*}}$, left panel) and absolute $g$-band magnitude ($M_{\mathrm{g}}$, right panel). Black filled circles represent galaxies with reliable GC system measurements in this work, and red solid lines show the best-fit relations. The fitted relations are $\log N_{\mathrm{GC}} = (1.280\pm0.178)\log R_{\mathrm{e,*}} + (1.819\pm0.045)$ and $\log N_{\mathrm{GC}} = (-0.247\pm0.023)M_{\mathrm{g}} - (2.572\pm0.441)$. Error bars indicate the uncertainties in $N_{\mathrm{GC}}$ propagated from the posterior distributions of the S\'ersic fits.}
\label{fig:gc_num_re_mag}
\end{figure*}

To ensure robust measurements, we discard systems in which the MCMC analysis fails to converge or in which the inferred S\'ersic parameters fall outside the adopted validity ranges ($0.1 < n < 8$ and $0.5 < R_{\mathrm{e,GC}}/R_{\mathrm{e,*}} < 10$). We also exclude poor fits, defined as those with reduced chi-square $\chi^2_{\mathrm{red}} \ge 3$. In addition, we require the radial coverage of the GC system to be sufficiently extended, adopting a field-coverage criterion of $0.9R_{\mathrm{max}}/R_{\mathrm{e,*}}>4$, and retain only systems with at least 30 GC candidates. For the remaining systems, we adopt the median of the posterior distribution as the preferred value of $R_{\mathrm{e,GC}}$, with uncertainties given by the 16th and 84th percentiles. 

Figure~\ref{fig:gc_gal_re} compares the effective radii of GC systems with the stellar effective radii of their host galaxies. To place our results in a broader context, we combine our measurements with the literature sample of \citet{2025ApJS..276...34L}. For galaxies common to both samples, we use our own measurements; galaxies unique to our sample are retained, while galaxies not included in our sample are supplemented from \citet{2025ApJS..276...34L}. This gives a combined sample of 150 galaxies, including 63 systems from this work and 87 systems supplemented from the literature. A linear fit in log--log space yields
\begin{equation}
\begin{aligned}
\log R_{\mathrm{e,GC}} & =
(0.997\pm0.029)\,\log R_{\mathrm{e,*}} \\
&\quad + (0.480\pm0.019),
\end{aligned}
\end{equation}
where both radii are in units of kpc. As shown in Figure~\ref{fig:gc_gal_re}, our measurements are broadly consistent with the literature sample, following a similar overall trend and scatter in the $R_{\mathrm{e,GC}}$--$R_{\mathrm{e,*}}$ plane. The combined sample has a median ratio of $R_{\mathrm{e,GC}}/R_{\mathrm{e,*}} \simeq 2.9$, indicating that GC systems are typically several times more extended than the stellar bodies of their host galaxies. Despite the clear correlation between $R_{\mathrm{e,GC}}$ and $R_{\mathrm{e,*}}$, its physical mechanism remains elusive and awaits confirmation from next-generation wide-field space surveys with larger and higher-quality datasets.

The total number of GCs in each system, $N_{\mathrm{GC}}$, is estimated by integrating the best-fitting S\'ersic profile, which is constructed using only the brighter half of the GC luminosity function. Given that the GC luminosity function is well described by a Gaussian, the total GC number can be approximated by multiplying this integral by a factor of 2. Uncertainties in $N_{\mathrm{GC}}$ are derived from the 16th and 84th percentiles of the posterior probability distributions of the S\'ersic parameters. Figure~\ref{fig:gc_num_re_mag} presents $N_{\mathrm{GC}}$ as a function of the stellar effective radius and absolute $g$-band magnitude of the host galaxies. As expected, larger and more luminous galaxies tend to host more GCs. We perform linear fits to the data points and obtain
\begin{align}
\log N_{\mathrm{GC}} &= (1.280\pm0.178)\,\log R_{\mathrm{e,*}} + (1.819\pm0.045), \\
\log N_{\mathrm{GC}} &= (-0.247\pm0.023)\,M_{\mathrm{g}} - (2.572\pm0.441),
\end{align}
where $R_{\mathrm{e,*}}$ is in units of kpc.

\begin{figure}
\begin{center}
\includegraphics[width=0.45\textwidth]{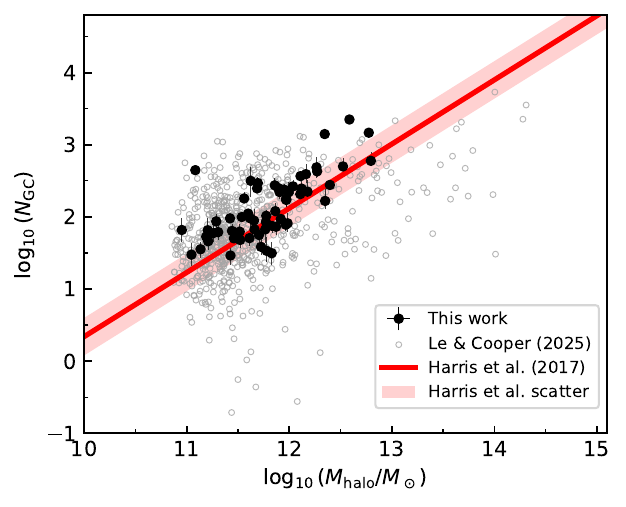}
\end{center}
\caption{Total number of GCs, $N_{\mathrm{GC}}$, as a function of host halo mass, $M_{\mathrm{halo}}$. Black filled circles represent galaxies in our sample, with error bars reflecting the uncertainties in both $N_{\mathrm{GC}}$ and $M_{\mathrm{halo}}$. The red solid line and shaded $\pm0.26$~dex region indicate the relation and reported rms scatter for early-type galaxies from \citet{2017ApJ...836...67H}. Gray open circles show measurements from the DESI Legacy Imaging Survey sample of \citet{2025ApJ...978...33L}.}
\label{fig:gc_num_halo_mass}
\end{figure}

Because the majority of GCs are believed to form earlier than the bulk of stars in galaxies, GCs are expected to trace the dark matter halo more directly than the stellar component of the central galaxy \citep{2006ARA&A..44..193B}. We estimate host halo masses using the CFHTLenS-based stellar-to-halo mass calibration of \citet{2015MNRAS.447..298H}, which also underlies the halo-mass estimates of \citet{2017ApJ...836...67H}. Specifically, we adopt the default parameters in Appendix~C of \citet{2015MNRAS.447..298H}, extrapolated to $z=0$. The stellar masses used in this calibration assume a Chabrier initial mass function. We therefore subtract 0.09~dex from our diet-Salpeter stellar masses listed in Table~\ref{tbl:sample_galaxies} before applying the relation \citep{2014MNRAS.437.2111V}. Here, $M_{\mathrm{halo}}\equiv M_{200c}$ is the mass enclosed within a radius whose mean density is 200 times the critical density. The halo-mass uncertainties reflect the difference between the halo masses inferred from the two photometric estimates and do not include intrinsic scatter in the adopted relation.

Figure~\ref{fig:gc_num_halo_mass} presents $N_{\mathrm{GC}}$ as a function of halo mass. For comparison, we plot the relation for early-type galaxies from \citet{2017ApJ...836...67H}, as well as measurements derived from a large, homogeneous sample of nearby galaxies from the DESI Legacy Imaging Survey \citep{2025ApJ...978...33L}. Our measurements tend to lie above the Harris et al.\ relation at a given inferred halo mass. Residual contamination in the GC candidate sample could lead to overestimated $N_{\mathrm{GC}}$, while differences in the photometry and stellar-mass estimates may also affect the inferred halo masses and contribute to this offset.

\begin{figure}
\begin{center}
\includegraphics[width=0.45\textwidth]{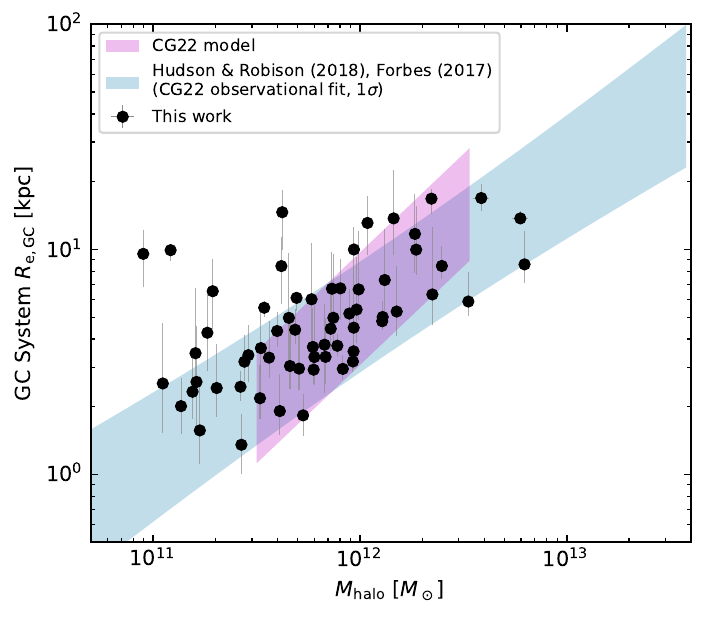}
\end{center}
\caption{GC-system effective radius versus host halo mass. Black filled circles show our measurements. The magenta region shows predictions for synthetic GC systems from the hierarchical globular cluster formation model of \citet{2022MNRAS.514.4736C} (hereafter CG22). The blue shaded region shows their fit to observations from \citet{2018MNRAS.477.3869H} and \citet{2017MNRAS.472L.104F}, including intrinsic scatter. Both comparison regions are converted from CG22's $M_h$ scale to our adopted $M_{200c}$ definition using their mean relation $\log_{10}(M_{200}/M_h)=0.10$.}
\label{fig:gc_re_halo_mass}
\end{figure}

We further compare the effective radii of GC systems with the halo masses of host galaxies in Figure~\ref{fig:gc_re_halo_mass}. The GC-system effective radius generally increases with halo mass, with most galaxies lying within or close to the observational relation shown in the figure. Over the modeled mass range, our measurements are also broadly consistent with the predictions of the hierarchical globular cluster formation model of \citet{2022MNRAS.514.4736C}. This agreement supports a connection between the spatial extent of GC systems and their host dark matter halos, complementing the relation between total GC number and halo mass discussed above.

\section{Summary}
\label{sec:concl}

In this work, we present a homogeneous analysis of GC systems in a sample of 45 nearby early-type galaxies observed with the HST ACS/WFC, supplemented with consistently processed ACSVCS and ACSFCS data. We develop and validate a multi-parameter GC selection pipeline that combines magnitude, concentration index, color, and \textsc{ishape}-based structural measurements, including an explicit cut on the GC half-light radius $r_{\mathrm{h}}$ and selection in the $M_{\mathrm{g}}$--$r_{\mathrm{h}}$ plane. Tests based on control fields and cross-matching with reference catalogs show that incorporating structural information significantly reduces contamination relative to the traditional color and concentration-index selection method, while preserving high completeness. This methodology ensures a robust and self-consistent GC sample for subsequent analysis. In the near future, wide-field space telescopes will substantially increase the number of GCs with measured structural parameters, and our pipeline provides an efficient and reliable method for GC selection in such datasets.

Based on this sample, we investigate the dependence of GC subpopulations on host galaxy luminosity. Luminous galaxies display pronounced color bimodality, whereas lower-luminosity systems typically exhibit weaker bimodality or nearly unimodal distributions dominated by blue GCs. The mean $g-z$ color of the red GC subpopulation correlates strongly with the host galaxy absolute magnitude $M_{\mathrm{g}}$, yielding a fitted slope of $-0.043\pm0.006$. In contrast, the blue GC component shows a much shallower dependence, with a slope of $-0.017\pm0.002$. The mean color of the full GC population has a fitted slope of $-0.041\pm0.005$.

By combining GCs from 36 non-shell galaxies into a composite GC system, we measure a global negative radial color gradient of $G_{g-z,\mathrm{all}}=-0.137\pm0.018$, indicating that GC colors become progressively bluer with increasing galactocentric distance. This result reflects both the intrinsic gradients within each subpopulation, with $G_{g-z,\mathrm{blue}}=-0.056\pm0.006$ and $G_{g-z,\mathrm{red}}=-0.053\pm0.007$, and the increasing dominance of the more spatially extended blue GCs at large galactocentric radii.

Within our sample, several shell galaxies exhibit systematically lower red GC fractions for their luminosities, with their color distributions being correspondingly less bimodal or nearly unimodal. This feature is consistent with recent accretion or merger activity, which may alter the relative contributions of metal-rich and metal-poor GCs and potentially introduce an intermediate-age component.

After correcting for distance-dependent resolution effects, we confirm a systematic dependence of the median GC half-light radius on host galaxy luminosity. For galaxies hosting at least 30 GC candidates and located within $D\leq27.5$~Mpc, the relation is $\widetilde{r}_{\mathrm{h}}=(0.130\pm0.023)M_{\mathrm{g}}+(5.327\pm0.436)$, where $\widetilde{r}_{\mathrm{h}}$ is in parsecs. The observed trend, in which GCs are systematically larger on average in lower-luminosity host galaxies, may be related to weaker tidal fields and lower-density environments.

We quantify the spatial extent of each GC system by fitting S\'ersic models to the projected number-density profiles. The GC-system effective radius correlates with the stellar effective radius of the host galaxy as $\log R_{\mathrm{e,GC}}=(0.997\pm0.029)\log R_{\mathrm{e,*}}+(0.480\pm0.019)$, where both radii are in kpc. The combined sample has a typical ratio of $R_{\mathrm{e,GC}}/R_{\mathrm{e,*}}\sim2.9$, demonstrating that GC systems are substantially more extended than the stellar component. The total number of GCs also increases with galaxy size and luminosity, following $\log N_{\mathrm{GC}}=(1.280\pm0.178)\log R_{\mathrm{e,*}}+(1.819\pm0.045)$ and $\log N_{\mathrm{GC}}=(-0.247\pm0.023)M_{\mathrm{g}}-(2.572\pm0.441)$, respectively.

The resulting measurements are broadly consistent with established $N_{\mathrm{GC}}$--$M_{\mathrm{halo}}$ scaling relations for early-type galaxies. The measured $R_{\mathrm{e,GC}}$ values are generally consistent with simulation predictions.

Taken together, these results contribute to the growing consensus on the structural and population properties of GC systems in nearby early-type galaxies. The selection methodology and empirical scaling relations established here provide a robust framework for future high-resolution, wide-field surveys and for systematic analyses of substantially larger and more diverse galaxy samples.

\acknowledgments
This work is supported by NSFC (12573022, 12595312, 12273021, 12595311, 12173025), the National Key R\&D Program of China (2023YFA1605600, 2023YFA1605601, 2023YFA1607800, 2023YFA1607804), 111 project (No.\ B20019), the Office of Science and Technology, Shanghai Municipal Government (grant Nos. 24DX1400100, ZJ2023-ZD-001), and the Key Laboratory for Particle Physics, Astrophysics and Cosmology, Ministry of Education. We thank the sponsorship from Yangyang Development Fund. The computations of this work are carried on Gravity supercomputer at the Department of Astronomy, Shanghai Jiao Tong University. 

S.L. acknowledges support from the National Research Foundation of Korea (NRF) grant funded by the Korea government (MSIT) (RS-2025-23524824; RS-2026-25475101).

WW is grateful for useful discussions with Prof. Yu Rong and Hongxin Zhang from USTC. 

We thank Gagandeep Anand from the HST Help Desk for valuable discussions and technical assistance regarding the reduction and analysis of the HST imaging data. We are grateful to William E. Harris for helpful discussions and for generously sharing details of his \textsc{Ishape} analysis procedures and comparison data products. We also thank S\o ren S. Larsen for helpful suggestions regarding the use of \textsc{Ishape} and PSF oversampling techniques.

The HST data used in this study were obtained from MAST (\dataset[doi:10.17909/gvns-rj60]{https://doi.org/10.17909/gvns-rj60}). The resulting GC candidate catalog is publicly available on Zenodo (\dataset[doi:10.5281/zenodo.23417604]{https://doi.org/10.5281/zenodo.23417604}).

\textit{Facility}: HST ACS/WFC

\textit{Software}: \textsc{SExtractor} \citep{1996A&AS..117..393B}, \textsc{AstroDrizzle} \citep{2012drzp.book.....G}, \textsc{SWarp} \citep{2010ascl.soft10068B}, \textsc{ishape} \citep{1999A&AS..139..393L}, \textsc{galfit} \citep{2010AJ....139.2097P}, \textsc{imfit} \citep{2015ApJ...799..226E}

\clearpage
\appendix
\renewcommand{\theequation}{A\arabic{equation}}
\setcounter{equation}{0}
\section{GC Color--Color Conversion}
\label{app:mag_conversion}

As summarized in Table~\ref{tab_gal_sample}, two HST imaging bands were used for each galaxy in our sample. The reference and supplementary galaxies drawn from the ACSVCS and ACSFCS surveys were observed in the F475W and F850LP bands. However, a number of galaxies in our sample were observed in different filter combinations, including F435W or F606W as the bluer band and F814W as the redder band. To ensure uniformity in the GC selection and subsequent analysis, we homogenize the photometric dataset by transforming the F435W and F606W measurements into the F475W band, and the F814W measurements into the F850LP band.

\begin{figure}
\centering
\includegraphics[width=0.9\linewidth]{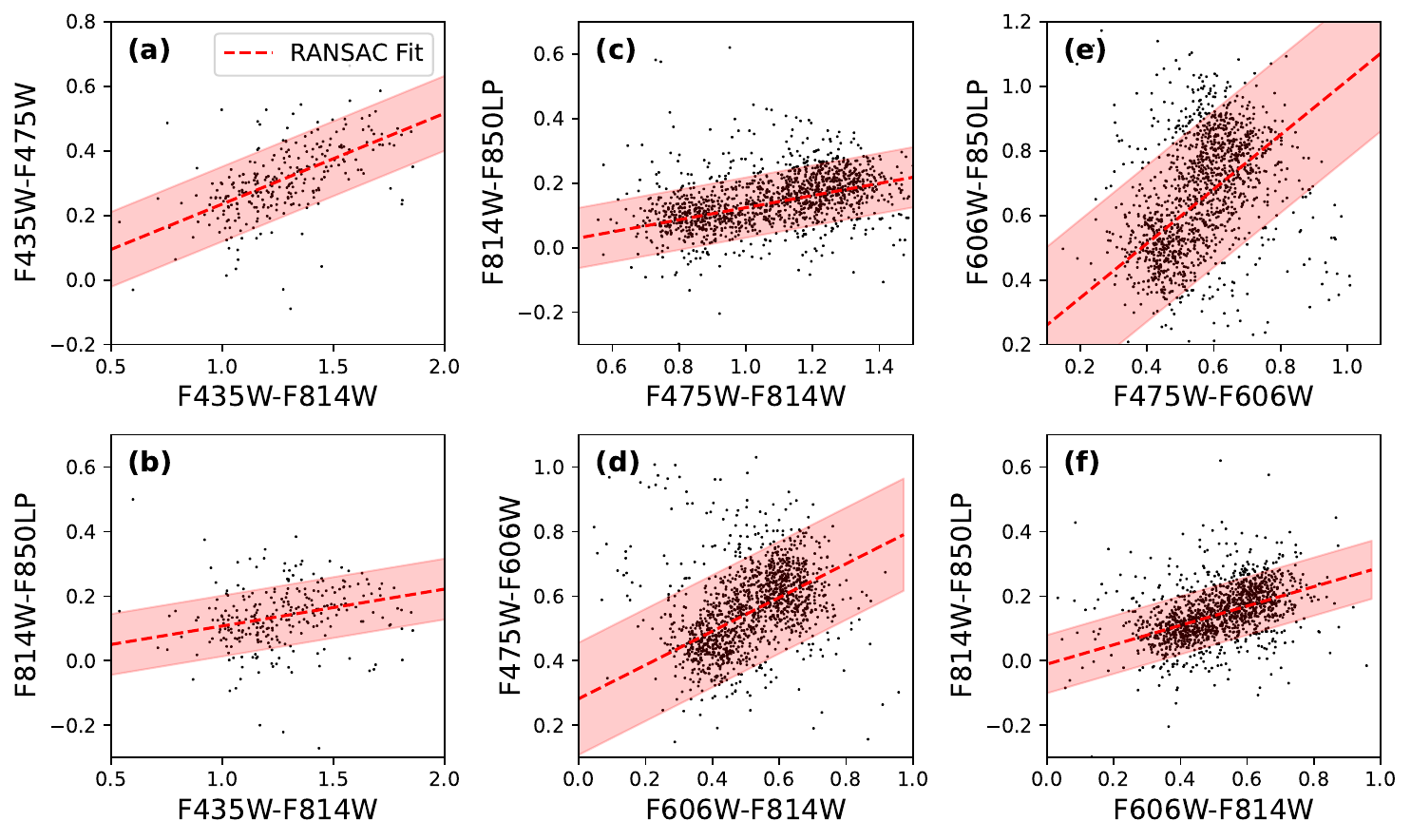}
\caption{Empirical GC color--color transformation relations adopted in this study. Panels (a) and (b) are derived from the GC system of NGC~1316, while panels (c)--(f) are based on GCs in M87. The black points show individual GCs. The red dashed lines represent the best-fit linear relations obtained using a RANSAC-based robust regression method, and the red shaded regions indicate the $1\sigma$ scatter of each fit. The corresponding fitting parameters are listed in Eq.~\ref{eq:mag_conversion}.}
\label{fig:mag_conversion}
\end{figure}

For this purpose, we use two galaxies with multi-band ACS/WFC imaging: M87, which has observations in the F475W, F606W, F814W, and F850LP bands, and NGC~1316, which has observations in the F435W, F475W, F814W, and F850LP bands. These two galaxies have been extensively studied in the ACSVCS and ACSFCS surveys, respectively \citep{2004ApJS..153..223C, 2007ApJS..169..213J}. We use the published GC catalogs for these systems to derive empirical color--color transformations between the different filters, as illustrated in Figure~\ref{fig:mag_conversion}. Specifically, panels (a) and (b) are derived from the GC system of NGC~1316, while panels (c)--(f) are based on M87. The resulting transformation relations are listed below:

\begin{subequations}
\begin{align}
\mathrm{F435W} - \mathrm{F475W} &= 0.281\,(\mathrm{F435W} - \mathrm{F814W}) - 0.046, 
& \sigma = 0.116~\mathrm{mag} \label{eq:mag_conv_a} \\
\mathrm{F814W} - \mathrm{F850LP} &= 0.114\,(\mathrm{F435W} - \mathrm{F814W}) - 0.007, 
& \sigma = 0.094~\mathrm{mag} \label{eq:mag_conv_b} \\
\mathrm{F814W} - \mathrm{F850LP} &= 0.188\,(\mathrm{F475W} - \mathrm{F814W}) - 0.064, 
& \sigma = 0.093~\mathrm{mag} \label{eq:mag_conv_c} \\
\mathrm{F475W} - \mathrm{F606W} &= 0.522\,(\mathrm{F606W} - \mathrm{F814W}) + 0.282,
& \sigma = 0.174~\mathrm{mag} \label{eq:mag_conv_d} \\
\mathrm{F606W} - \mathrm{F850LP} &= 0.842\,(\mathrm{F475W} - \mathrm{F606W}) + 0.176,
& \sigma = 0.242~\mathrm{mag} \label{eq:mag_conv_e} \\
\mathrm{F814W} - \mathrm{F850LP} &= 0.300\,(\mathrm{F606W} - \mathrm{F814W}) - 0.011, 
& \sigma = 0.090~\mathrm{mag} \label{eq:mag_conv_f}
\end{align}
\label{eq:mag_conversion}
\end{subequations}

\section{Mock Tests of \textsc{ishape} Half-light Radius Measurements}
\label{app:mock_test}

To evaluate the reliability of the $r_{\mathrm{h}}$ fitting results and to investigate the threshold for accurate $r_{\mathrm{h}}$ measurements with \textsc{ishape}, we performed a series of mock tests using artificial GC sources. The \textsc{ishape} software and its associated package \textsc{baolab} provide the necessary tools for constructing these mock data.

Starting from the positions of real sources in an image, a set of empty background locations, defined as positions sufficiently separated from real sources in both RA and Dec, was identified. For each single-exposure frame (\texttt{flc}) and for each mock source, the corresponding PSF at the designated position was obtained from the official ePSF models and interpolated to the 10$\times$-subsampled scale. Using the subsampled PSF and a predefined FWHM value, \textsc{baolab}/\texttt{mkcmppsf} generated a 10$\times$-subsampled PSF-convolved King model. With this model, \textsc{baolab}/\texttt{mksynth} produced a normally sampled synthetic image at a given magnitude, including both Poisson noise and readout noise. Each mock source was then inserted into its corresponding position in the real single-exposure frames, preserving the local background and thus naturally including realistic noise. The frames were processed through the same drizzle procedure used for the real data to produce the final \texttt{drc} images. Cutouts of the artificial sources, together with their corresponding 10$\times$-subsampled drizzled PSFs, were fitted with \textsc{ishape}.

We performed two sets of mock tests. The first test was designed to determine the practical resolution limit of our \textsc{ishape} measurements in pixel units, while the second test was designed to estimate the systematic distance-dependent size bias that remains within the usable distance range.

\begin{figure}
\begin{center}
\includegraphics[width=0.9\textwidth]{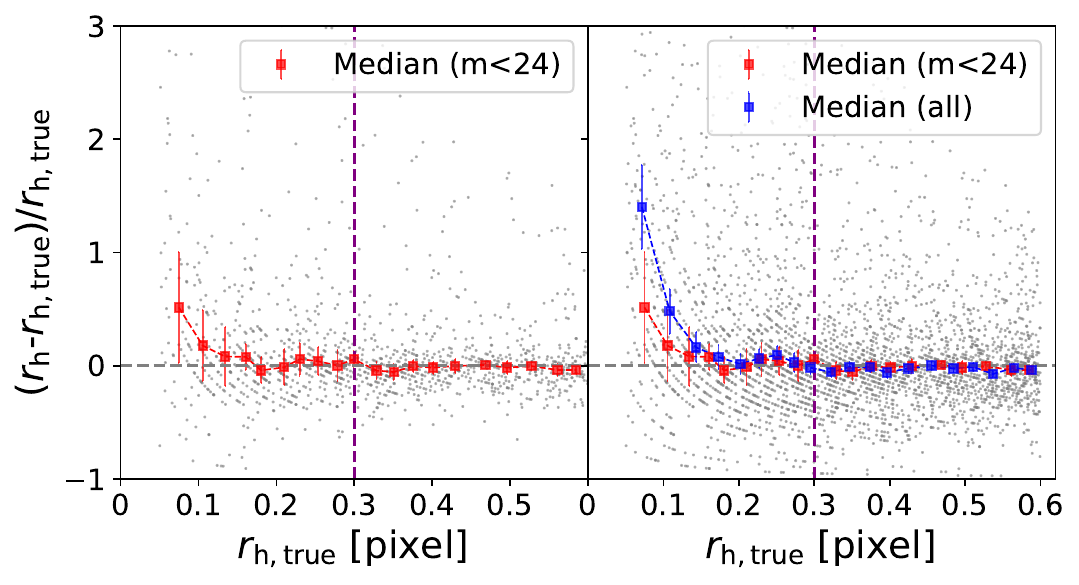}
\end{center}
\caption{Mock fitting test of \textsc{ishape}-generated King-model sources (gray points) with half-light radii $r_{\mathrm{h}}$ uniformly distributed between 0.05 and 0.6 pixels. The x-axis shows the input true $r_{\mathrm{h}}$, while the y-axis shows the fractional error between measured and true $r_{\mathrm{h}}$. Left and right panels show relatively bright sources ($m<24$) and the full sample, respectively. Colored symbols with error bars show the median fractional error in bins of $r_{\mathrm{h}}$ (standard error). The bright-subsample median is shown in red in both panels and is overplotted in the right panel for comparison, while the full-sample median is shown in blue in the right panel. The vertical dashed line marks $r_{\mathrm{h}} = 0.3$ pixels, below which the measurements become progressively less reliable, with both increased scatter and systematic offsets.}
\label{fig:uni_mock}
\end{figure}

\begin{figure}
\begin{center}
\includegraphics[width=0.8\textwidth]{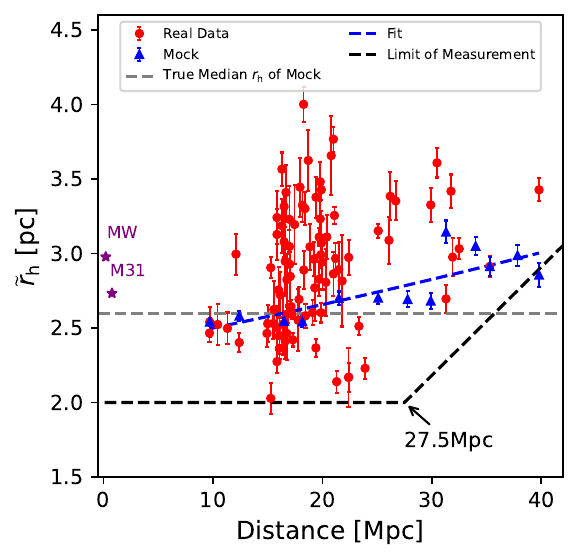}
\end{center}
\caption{Median GC half-light radius, $r_{\mathrm{h}}$, as a function of galaxy distance. Red points show galaxies with at least 50 GC candidates, while blue points show the corresponding mock data resembling M87 GCs at each galaxy's distance. Mock tests were performed for 13 galaxies spanning a range of distances. Error bars on both the red and blue points represent the bootstrap uncertainties of the median $r_{\mathrm{h}}$. Both real and mock data exhibit a systematic increase in measured $r_{\mathrm{h}}$ with distance, reflecting the limited spatial resolution of the images. Purple stars indicate median $r_{\mathrm{h}}$ values for GCs in the MW \citep{2010arXiv1012.3224H} and in M31 \citep{2004A&A...416..917G}. The black dashed line indicates the practical measurement limit from the pixel-scale, uniform-$r_{\mathrm{h}}$ mock tests (Figure~\ref{fig:uni_mock}). Using this limit, the threshold distance for reliably resolving GCs down to 2~pc is 27.5~Mpc (black arrow). Beyond this distance, the minimum GC size that can be accurately measured increases with distance (black dashed line).}
\label{fig:median_rh_distance}
\end{figure}

For the first scenario, the mock sources were generated with $r_{\mathrm{h}}$ uniformly distributed between 0.05 and 0.6 pixels and with magnitudes drawn to match those of M87 GCs. In this case, \texttt{FWHMMAX} and \texttt{FITRAD} were fixed at 1 and 20 pixels, respectively, to simplify the test, while all other \textsc{ishape} parameters were set according to Table~\ref{tbl:Ishape_parameter}. The fractional error between the measured and true $r_{\mathrm{h}}$ (Figure~\ref{fig:uni_mock}) indicates that reliable measurements are achieved down to $r_{\mathrm{h}} \sim 0.3$ pixel. When translated to physical scale using the pixel scale of our images, this limit corresponds to a practical threshold distance of 27.5~Mpc for reliably resolving GCs down to $r_{\mathrm{h}} \sim 2~\mathrm{pc}$, as indicated by the black dashed line and arrow in Figure~\ref{fig:median_rh_distance}. Brighter sources generally show smaller fractional errors, but this effect is not further quantified in this work.

The second scenario aims to quantify the systematic bias in measured $r_{\mathrm{h}}$ for GCs at different galaxy distances. In this case, \texttt{FWHMMAX} and \texttt{FITRAD} were set following the same three-stage fitting procedure used for the real data (i.e., the original, twice, and five times \texttt{FWHMMAX}, with distance-dependent \texttt{FITRAD}; see Section~\ref{subsubsec:ishape_params}), while all other parameters were kept consistent with Table~\ref{tbl:Ishape_parameter}. A sample of 13 galaxies spanning a range of distances was selected. Using the absolute magnitude and $r_{\mathrm{h}}$ distributions of M87 GCs as a reference, these distributions were first converted to apparent magnitudes and $r_{\mathrm{h}}$ in pixel units at the distance of each target galaxy. From the resulting distance-scaled distributions, 1500 mock sources were then generated for each galaxy by randomly drawing parameters.

The resulting median $r_{\mathrm{h}}$ of the mock sources as a function of galaxy distance was compared to the measured median $r_{\mathrm{h}}$ of real GCs (Figure~\ref{fig:median_rh_distance}). Only galaxies with at least 50 GC candidates are plotted in red; this more conservative threshold ensures that the median values are representative and not dominated by small-number statistics. The mock data exhibit the same systematic increase of $r_{\mathrm{h}}$ with distance as the real observations, although the trend is weaker. This is likely because the mock tests do not include all observational systematics present in the real images. In particular, each mock source is fitted using a predefined PSF at its location, meaning that the fitting assumes the exact PSF used to generate the source. In real observations, uncertainties in the empirical PSF, background variations, and crowding effects can further increase the measured $r_{\mathrm{h}}$ with distance. Therefore, the correction derived below should be regarded as a conservative first-order correction for the distance-dependent size bias.

A simple quadratic relation was fitted to the median recovered mock sizes:
\begin{equation}
r_{\mathrm{h,mock}}(d) = a_2 d^2 + a_1 d + a_0,
\end{equation}
where $r_{\mathrm{h,mock}}$ is in pc and distance $d$ is in Mpc. The coefficients are $a_2 = 5.605\times10^{-5}$, $a_1 = 1.410\times10^{-2}$, and $a_0 = 2.353$. We then normalize the measured GC sizes to a reference distance of 10~Mpc by correcting for the relative offset inferred from the mock tests:
\begin{equation}
r_{\mathrm{h,corr}} =
r_{\mathrm{h,obs}} -
\left[
r_{\mathrm{h,mock}}(d) -
r_{\mathrm{h,mock}}(10~\mathrm{Mpc})
\right].
\end{equation}
This correction places GC sizes measured at different distances on a common reference scale prior to the analysis of GC $r_{\mathrm{h}}$ in Section~\ref{subsec:gc_rh}.

\clearpage

\bibliography{my}

\end{document}